\pdfoutput=1
\newif\ifarxiv \arxivtrue  %
\ifarxiv \PassOptionsToClass{nolineno}{socg-lipics-v2021}\fi
\documentclass[a4paper,UKenglish,cleveref,autoref,thm-restate]{socg-lipics-v2021}

\ifarxiv
  \hideLIPIcs                       %
  \def\comment#1{}                  %
  \makeatletter
  \let\@oddfoot\@empty %
  \makeatother

\else
  \def\comment#1{{\color{teal}#1}}
\fi

\usepackage{mathtools}
\usepackage{microtype}

\usepackage{tikz}
\usetikzlibrary{arrows.meta,calc}
\definecolor{level0}{RGB}{0,114,178}
\definecolor{level1}{RGB}{213,94,0}

\newif\ifinappendix
\inappendixfalse

\newcommand{\IfAppendix}[2]{%
  \ifinappendix #1\else #2\fi
}

\newcommand{\restateref}[1]{%
  \IfAppendix
    {\hyperref[#1]{$\star$}}
    {\hyperref[#1*]{$\star$}}%
}

\newcommand{\R}{\mathbb{R}}

\newcommand{\FN}{\operatorname{FN}}
\newcommand{\B}{\overline{B}}
\newcommand{\e}{\mathbf{e}}
\newcommand{\vt}{\vartheta}
\newcommand{\conv}{\operatorname{conv}}
\newcommand{\Zm}{\mathbb{Z}/m\mathbb{Z}}

\title{Towards Characterizing Farthest Neighbor Graphs}
\titlerunning{Farthest Neighbor Graphs}

\author{Oswin Aichholzer}{Institute of Algorithms and Theory, Graz University of Technology, Austria}{oswin.aichholzer@tugraz.at}{https://orcid.org/0000-0002-2364-0583}{}

\author{Eliška Červenková}{Department of Applied Mathematics, Faculty of Mathematics and Physics, Charles University, Prague, Czech Republic}{cervenel@kam.mff.cuni.cz}{https://orcid.org/0009-0009-1357-8366}{Supported by grant no.\ 23-04949X of the Czech Science Foundation (GA\v{C}R).}

\author{Stefan Felsner}{Institut für Mathematik, Technische Universität Berlin, Germany}{felsner@math.tu-berlin.de}{https://orcid.org/0000-0002-6150-1998}{}

\author{Jelena Glišić}{Department of Applied Mathematics, Faculty of Mathematics and Physics, Charles University, Prague, Czech Republic}{glisic@kam.mff.cuni.cz}{https://orcid.org/0009-0002-0792-3070}{Supported by grant no.\ 23-04949X of the Czech Science Foundation (GA\v{C}R) and by the Charles University Grant Agency (GAUK) project no.\ 450526.}

\author{Jan Kratochvíl}{Department of Applied Mathematics, Faculty of Mathematics and Physics, Charles University, Prague, Czech Republic}{honza@kam.mff.cuni.cz}{https://orcid.org/0000-0002-2620-6133}{Supported by grant no.\ 23-04949X of the Czech Science Foundation (GA\v{C}R).}

\author{Günter Rote}{Institut für Informatik, Freie Universität Berlin, Germany}{rote@inf.fu-berlin.de}{https://orcid.org/0000-0002-0351-5945}{}

\author{Morteza Saghafian}{Algorithms and Complexity Group, TU Wien, Austria}{msaghafi@ac.tuwien.ac.at}{https://orcid.org/0000-0002-4201-5775}{}

\author{Maria Saumell}{Department of Theoretical Computer Science, Faculty of Information Technology, Czech Technical University in Prague, Czech Republic}{maria.saumell@fit.cvut.cz}{https://orcid.org/0000-0002-4704-2609}{Supported by grant no.\ 23-04949X of the Czech Science Foundation (GA\v{C}R).}

\authorrunning{O.\,Aichholzer, E.\,Červenková, S.\,Felsner, J.\,Glišić, J.\,Kratochvíl, G.\,Rote, M.\,Saghafian, M.\,Saumell}
\authorrunning{Aichholzer, Červenková, Felsner, Glišić, Kratochvíl, Rote, Saghafian, and Saumell}

\Copyright{Oswin Aichholzer, Eliška Červenková, Stefan Felsner, Jelena Glišić, Jan Kratochvíl, Günter Rote, Morteza Saghafian, and Maria Saumell}



\category{}
\relatedversion{}

\EventEditors{John Q. Open and Joan R. Access}
\EventNoEds{2}
\EventLongTitle{42nd Conference on Very Important Topics (CVIT 2016)}
\EventShortTitle{CVIT 2016}
\EventAcronym{CVIT}
\EventYear{2016}
\EventDate{December 24--27, 2016}
\EventLocation{Little Whinging, United Kingdom}
\EventLogo{}
\SeriesVolume{42}
\ArticleNo{23}

\begin{document}
\maketitle

\begin{abstract}
    Distances contain relevant information about point sets. The study of geometric graphs defined by distance conditions belongs to the core of computational geometry and graph drawing. In a farthest-neighbor graph, each point has directed edges pointing to all points that maximize the distance from it. We review the characterization of the directed farthest-neighbor graphs of point sets in the plane in the generic case, where all the farthest neighbors are unique. As our main result, for point sets that do not satisfy this property, we characterize those graphs that contain a directed cycle of length greater than $2$.
\end{abstract}

\section{Introduction}

Given a finite set $P$ of points in the plane, joining every point to its
nearest neighbors in $P$ yields a directed graph, the \emph{nearest-neighbor
graph} of $P$. Nearest-neighbor graphs are among the most studied proximity
graphs in computational geometry; see, e.g.,~\cite{EPY97}. A natural question
is which directed graphs arise in this way, and for nearest neighbors the
answer is known to be hard: deciding whether a given graph is isomorphic to the nearest-neighbor graph of a planar point set is NP-hard~\cite{EW96}.

In this paper we study the same question for the opposite relation, in which
every point is joined to its \emph{farthest} neighbors. Farthest-neighbor
graphs appear, for instance, in algorithms for Euclidean maximum spanning
trees~\cite{MPSY90}, and they are closely tied to two classical objects: the
farthest-point Voronoi diagram and the diameter of a point set. In contrast
to the nearest-neighbor case, the farthest-neighbor graphs turn out to admit
explicit combinatorial characterizations.

Throughout, $\|\cdot\|$ denotes the Euclidean norm and $P\subset\mathbb{R}^2$
is a finite point set with at least two points. A point $q\in P$ is a \emph{farthest neighbor} of $p\in P$ if it maximizes $\|p-q\|$ over
$P$. The \emph{farthest-neighbor graph} of $P$, denoted
$\FN(P)$, is the directed graph with vertex set $P$ and an edge $p\to q$
whenever $q$ is a farthest neighbor of $p$. We say that $P$ has \emph{unique
farthest neighbors} if every point of $P$ has exactly one farthest neighbor,
that is, if every vertex of $\FN(P)$ has outdegree exactly~$1$. A directed
graph $G$ is \emph{realizable} if it is isomorphic to $\FN(P)$ for some finite
point set $P\subset\mathbb{R}^2$; such a point set is a \emph{realization}
of~$G$.

We first consider point sets with unique farthest neighbors. In this
case $\FN(P)$ has two simple properties: every vertex has outdegree
exactly~$1$, and every directed cycle has length~$2$. We explicitely
construct point sets with such farthest-neighbor graph (Theorem~\ref{thm:unique}).
Apparently the characterization had also been obtained by
Ranđelović~\cite[Theorem 4.1 and Lemma 4.3]{Randjelovic24}.
Observe that by the characterization a point can be the unique
farthest neighbor of arbitrarily many points, whereas in nearest-neighbor
graphs the in-degree is bounded by a constant.

Without uniqueness, ties allow longer directed cycles. For the vertices of a
regular $(2k+1)$-gon, every vertex has the two opposite vertices as farthest
neighbors, and $\FN(P)$ contains a directed cycle of length $2k+1$. Our main
result shows that such a cycle forces a rigid global structure
(Theorem~\ref{thm:general}). A realizable graph with a directed cycle of
length at least~$3$ is connected, and all of its vertices are arranged around
an odd cycle of bidirected edges, in a pattern governed by a dissection of a convex $(2k+1)$-gon.
Theorem~\ref{thm:general} is a first step towards characterizing all
farthest-neighbor graphs in the non-generic case. It completely settles one
of the two subcases into which this case splits (see
Section~\ref{sec:results}), and, to our knowledge, it is the first
realizability result for farthest-neighbor graphs with ties. We discuss the
other subcase at the end of Section~\ref{sec:results}.

\subsection{Our results}\label{sec:results}

\subparagraph{Unique farthest neighbors.}
Let $P$ have unique farthest neighbors, so that every vertex of $\FN(P)$ has
outdegree exactly~$1$. Then every directed cycle of $\FN(P)$ has length~$2$. Otherwise let $t \geq 3$, and let $p_1\to p_2\to\dots\to p_t\to p_1$ be a
directed cycle of $\FN(P)$, with indices modulo~$t$. Since $p_{i+1}$ is the
farthest neighbor of $p_i$ and $p_{i-1}\notin \{p_i, p_{i+1}\}$, we have
$\|p_i-p_{i+1}\|>\|p_i-p_{i-1}\|$ for every~$i$. Going once around the
cycle yields a contradiction.

In a finite weakly connected directed graph in which every vertex has
outdegree exactly~$1$, there is exactly one directed cycle, and every other
vertex has a directed path to it. When this cycle has length~$2$, the graph
has the following form.

\begin{definition}\label{def:edge-rooted}
Let $T$ be a finite tree and let $uv$ be an edge of $T$, called the
\emph{root edge}. The \emph{edge-rooted in-tree} obtained from $T$ and $uv$
is the directed graph on $V(T)$ in which $uv$ is replaced by the two edges
$u\to v$ and $v\to u$, and every other edge $xy$ of $T$ is oriented as
$x\to y$ if $y$ lies on the unique path in $T$ from $x$ to $\{u,v\}$.
\end{definition}

Equivalently, a weakly connected directed graph is an edge-rooted in-tree if
and only if every vertex has outdegree exactly~$1$ and every directed cycle
has length~$2$. The argument above therefore shows that every weakly
connected component of $\FN(P)$ is an edge-rooted in-tree.
Our first theorem shows that there are no further restrictions.

\begin{theorem}
\label{thm:unique}
  A directed graph $G$ is isomorphic to the farthest-neighbor graph of a finite
  point set in the plane with unique farthest neighbors if and only if every
  weakly connected component of $G$ is an edge-rooted in-tree.
\end{theorem}

As mentioned before an equivalent result had been obtained by Ranđelović~\cite{Randjelovic24}.

Every realization of a directed graph in which all outdegrees equal~$1$ has
unique farthest neighbors. Theorem~\ref{thm:unique} thus yields a linear-time
test for whether such a graph is realizable.

\subparagraph{General farthest neighbors.}
The first part of the argument above does not use uniqueness: in every
farthest-neighbor graph, all edges of a directed cycle have the same length.
Hence directed cycles of length at least~$3$ can only arise from ties, and
they do arise. Let $k\ge 1$ and $m=2k+1$, and let $P$ be the vertex set of a
regular $m$-gon, labelled $v_0,\dots,v_{m-1}$ in cyclic order, with labels in $\mathbb{Z}/m\mathbb{Z}$ (that is, the indices are taken modulo $m$, e.g. $v_m=v_0$). The farthest neighbors of $v_i$ are $v_{i+k}$ and
$v_{i-k}=v_{i+k+1}$, so $\FN(P)$ consists of the $m$ pairs of edges
$v_i\to v_{i+k}$ and $v_{i+k}\to v_i$. Since $k$ and $m$ are coprime, the
edges $v_i\to v_{i+k}$ form a directed cycle of length~$m$. Adding the center
of the polygon to $P$ does not change the farthest neighbors of the $v_i$, and
creates a vertex with an edge to every $v_i$ and no incoming edges.
Theorem~\ref{thm:general} below shows that every realizable graph with a
directed cycle of length at least~$3$ arises from such a cycle by attaching
vertices of a few kinds, in a pattern governed by a dissection of a convex
polygon.

To describe these graphs, we use a convex polygon only as a combinatorial
template. Let $Q_m$ be a convex polygon whose vertices are labelled
$0,1,\dots,m-1$ in cyclic order, with labels in $\mathbb{Z}/m\mathbb{Z}$.
A \emph{dissection} $\mathcal D$ of $Q_m$ is a (possibly empty) set of
pairwise non-crossing diagonals of $Q_m$. The diagonals in $\mathcal D$
divide $Q_m$ into convex polygons, the \emph{regions} of $\mathcal D$. The
sides of $Q_m$ together with the diagonals in $\mathcal D$ are the
\emph{segments} of $\mathcal D$. We identify every region with the set of
labels of its vertices, and every segment with the pair of labels of its
endpoints. Thus a region is a set $F\subseteq\mathbb{Z}/m\mathbb{Z}$ with
$|F|\ge 3$, a segment is a pair $\{i,j\}\subseteq\mathbb{Z}/m\mathbb{Z}$, and
both depend only on the labels, but not on the shape of~$Q_m$.

\begin{definition}\label{def:hairy}
Let $k\ge 1$, $m=2k+1$, and let $\mathcal D$ be a dissection of $Q_m$.
A directed graph $G$ is \emph{$\mathcal D$-hairy} if its vertex set is the
disjoint union of $m$ distinct \emph{core vertices} $v_i$,
$i\in\mathbb{Z}/m\mathbb{Z}$, and a set of \emph{hairs} (non core vertices), such that the
following hold.
\begin{enumerate}
  \item[(H1)] The edges between core vertices are exactly $v_i\to v_{i+k}$
    and $v_{i+k}\to v_i$ for $i\in\mathbb{Z}/m\mathbb{Z}$.
  \item[(H2)] Every hair has outgoing edges only to core vertices, and its
    set of out-neighbors is $\{v_i : i\in S\}$, where $S$ is a region of
    $\mathcal D$, a segment of $\mathcal D$, or a single label~$\{i\}$.
  \item[(H3)] For every region $F$ of $\mathcal D$, at most one hair has
    $\{v_i : i\in F\}$ as its set of out-neighbors.
  \item[(H4)] Hairs have no incoming edges, with one exception: a hair whose
    only out-neighbor is $v_i$ may have the incoming edge from~$v_i$.
\end{enumerate}
A directed graph is a \emph{hairy-dissection graph} if it is
$\mathcal D$-hairy for some $k\ge 1$ and some dissection $\mathcal D$
of~$Q_{2k+1}$.
\end{definition}

\begin{figure}[htbp]
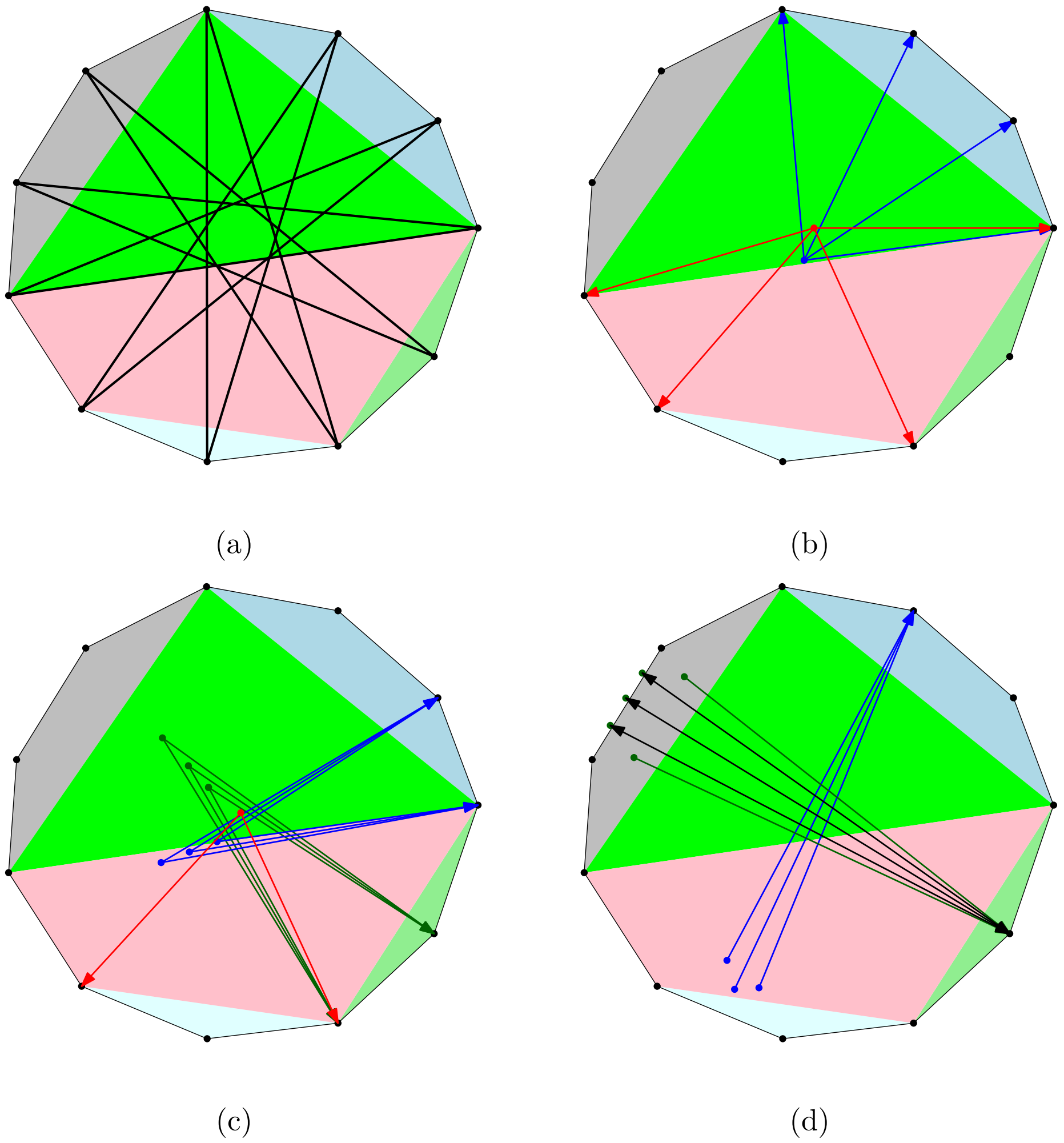

  \centering
  \tabskip = 10pt plus 1 fill
  \halign to \textwidth{&\hfil#\hfil\cr
    \includegraphics[width=0.42\textwidth,page=2]{dissection.pdf}
    &
    \includegraphics[width=0.42\textwidth,page=3]{dissection.pdf}
    \cr
    (a)&(b)\cr
    \includegraphics[width=0.42\textwidth,page=4]{dissection.pdf}
    &
    \includegraphics[width=0.42\textwidth,page=5]{dissection.pdf}
    \cr
    (c)&(d)\cr
  }
    \caption{Hairy-dissection graph for $m=11$ where the dissection of the 11-gon is indicated by colored faces: (a) core edges (b) region hairs (c) segment hairs (d) leaf and mutual hairs.}
    \label{fig:hairy-dissection}
  \end{figure}

By (H2) and (H4), every hair $w$ is of exactly one of four kinds. A
\emph{region hair} has edges to $v_i$ for all $i$ in a region of
$\mathcal D$. A \emph{segment hair} has edges to $v_i$ and $v_j$ for a
segment $\{i,j\}$. A \emph{leaf hair} has a single edge $w\to v_i$. A
\emph{mutual hair} has the two edges $w\to v_i$ and $v_i\to w$. See
Figure~\ref{fig:hairy-dissection} for examples of all four types.
By~(H1), every hairy-dissection graph contains the
directed cycle $v_0\to v_k\to v_{2k}\to\dots\to v_0$ of length $m\ge 3$.
The regular $m$-gon above realizes the $\emptyset$-hairy graph without
hairs, and its center realizes a region hair for the unique region
$\mathbb{Z}/m\mathbb{Z}$ of the empty dissection.

\begin{theorem}\label{thm:general}
  Let $G$ be a directed graph with a directed cycle of length at least $3$.
  Then $G$ is isomorphic to the farthest-neighbor graph of a finite point set
  in the plane if and only if $G$ is a hairy-dissection graph.
\end{theorem}

\subparagraph{Geometric interpretation.}
The structure of a hairy-dissection graph reflects the geometry of its
realizations; see Figure~\ref{fig:hairy-dissection}. Let $P$ be a
realization of a $\mathcal D$-hairy graph, and identify every vertex with its
point. All core edges - that is, edges whose endpoints are core vertices - lie on a common directed cycle, so they have the same
length~$d$, and since every point of $P$ has a core point as a farthest
neighbor, $d$ is the diameter of~$P$. Hence the core points are the
vertices of a Reuleaux polygon $R$ of width~$d$ (Figure~\ref{fig:reuleaux}(a)), appearing around $R$ in the
order $v_0,v_1,\dots,v_{m-1}$. Every other point of $P$ lies in~$R$. A
mutual hair at $v_i$ is at distance $d$ from $v_i$, so it lies on the arc of
$R$ centered at $v_i$, between $v_{i+k}$ and $v_{i+k+1}$. The other hairs are
placed by the farthest-point Voronoi diagram of the core points:
\begin{itemize}
  \item a leaf hair at $v_i$ lies in the interior of the farthest-point
    Voronoi region of $v_i$;
  \item a segment hair for $\{i,j\}$ lies on the Voronoi edge separating the
    regions of $v_i$ and $v_j$;
  \item a region hair for $F$ lies at the Voronoi vertex equidistant from
    $\{v_i : i\in F\}$.
\end{itemize}
The dual of this diagram, the farthest-point Delaunay subdivision of the core
points, is a dissection of their convex hull, whose vertices carry the labels
of $Q_m$ in the same cyclic order. The hairs of $G$ use only regions and
segments of this subdivision, and the sides of $Q_m$ correspond to the
unbounded Voronoi edges.

\subparagraph{Remaining cases.}
The remaining point sets have ties, but their farthest-neighbor graph has no
directed cycle of length at least~3. Then every strongly connected component
with at least two vertices is a bidirected tree whose edges pairwise
intersect (Lemma~\ref{lem:crossing}), and hence a caterpillar~\cite{Woo71}.
Several such caterpillars can be connected via specific directed acyclic graphs.
We will elaborate on the full characterization of these graphs in future work.

\subsection{Related work}

\subparagraph{Realizability of proximity graphs.}
Which abstract graphs arise as proximity graphs of planar point sets is a
classical question in computational geometry and graph drawing. For several
proximity relations, the realization problem is hard. Using their logic engine
technique, Eades and Whitesides showed that recognizing nearest-neighbor
graphs~\cite{EW96} and Euclidean minimum spanning trees~\cite{EW96b} is
NP-hard. The exact complexity of the realization problem for (mutual)
nearest-neighbor graphs is listed as open in the compendium of Schaefer,
Cardinal and Miltzow~\cite{SCM24}. On the positive side, every tree of
maximum degree at most five can be realized as a Euclidean minimum spanning
tree~\cite{MS92}. Bose, Lenhart and Liotta~\cite{BLL96} characterized the
trees that can be realized as relative neighborhood graphs, Gabriel graphs
and related proximity graphs, and their characterizations yield linear-time
recognition algorithms. More recently, Schibler, Suri and
Xue~\cite{SSX25} studied realizations of $k$-nearest-neighbor graphs. They
decide realizability on the line in $O(kn)$ time, and in every fixed
dimension $d\ge 2$ they compute an embedding that realizes all but an
$\varepsilon$-fraction of the edges, or conclude that no realization exists.
Our results add farthest-neighbor graphs to the proximity graphs with exact
characterizations; with unique farthest neighbors, the characterization also
gives a linear-time recognition algorithm.

\subparagraph{Nearest-neighbor graphs.}
Eppstein, Paterson and Yao~\cite{EPY97} studied structural properties of
nearest-neighbor graphs, such as the relation between the size and the depth
of their components. With unique nearest neighbors, the argument of
Section~\ref{sec:results} with reversed inequalities shows that every weakly
connected component of a nearest-neighbor graph is again an edge-rooted
in-tree. As noted above, however, the in-degree of a nearest-neighbor graph
in the plane is bounded by a constant, so not every edge-rooted in-tree is
realizable as a nearest-neighbor graph. Theorem~\ref{thm:unique} shows that
farthest-neighbor graphs have no such obstruction.

\subparagraph{Farthest neighbors and farthest-point Voronoi diagrams.}
Farthest neighbors have mostly been studied from an algorithmic point of
view. Monma, Paterson, Suri and Yao~\cite{MPSY90} compute Euclidean maximum
spanning trees starting from the farthest-neighbor graph. They consider solely the case of unique farthest neighbor and identify relevant properties of the farthest-neighbor graph, but do not tackle the question of realizability of digraphs satisfying these properties.
Ranđelović~\cite{Randjelovic24}
studied which nearest- and farthest-point maps arise in metric spaces with
pairwise distinct distances. He showed that the farthest-point maps of such
spaces are exactly the fixed-point-free maps whose functional graph has no
cycle of length greater than~$2$, and that all of them are realizable in the
plane~\cite[Theorem~4.1 and Lemma~4.3]{Randjelovic24}; this yields
Theorem~\ref{thm:unique}.
His construction places the points near an ellipse and chooses them by a
continuity argument. In Section~\ref{sec:proof-unique} we give an independent
proof based on a different, fully explicit construction, in which all
constants and positions are given in closed form; this makes the precision of
the realization explicit (Section~\ref{sec:discussion}). We include it to keep
the paper self-contained, and because we expect its pivot-and-sightline
technique to be useful for the remaining case.

For the vertices
of a convex polygon, a farthest neighbor of every vertex can be computed in
linear time with the matrix-searching technique of Aggarwal, Klawe, Moran,
Shor and Wilber~\cite{AKMSW87}. Farthest neighbors are encoded by the
farthest-point Voronoi diagram~\cite{AKL13}. In this diagram only the
vertices of the convex hull have nonempty regions, and the diagram itself is
a tree. Its dual, the farthest-point Delaunay subdivision, is a dissection of
the convex hull, and this dissection is what appears in
Theorem~\ref{thm:general}.

\subparagraph{Diameters.}
Two points of $P$ at distance equal to the diameter of $P$ are farthest
neighbors of each other, so every diameter pair is joined by edges in both
directions in $\FN(P)$. A planar set of $n$ points has at most $n$ diameter
pairs, a result going back to Hopf and Pannwitz~\cite{HP34} and
Erd\H{o}s~\cite{Erd46}. The key observation is that any two diameter segments
intersect. The vertices of a regular $(2k+1)$-gon, and more generally of any
Reuleaux polygon with $2k+1$ vertices, determine $2k+1$ diameter pairs. Such
configurations are at the heart of Theorem~\ref{thm:general}: in a
realization of a hairy-dissection graph, the core vertices are the vertices
of a Reuleaux polygon, and the pairs joined by edges in both directions are
exactly the diameter pairs.

\subsection{Organization}

Section~\ref{sec:proof-unique} gives our independent proof of Theorem~\ref{thm:unique}, and Section~\ref{sec:proof-general} proves our main result, Theorem~\ref{thm:general}.

\section{Proof of Theorem~\ref{thm:unique}}\label{sec:proof-unique}

Necessity was shown in Section~\ref{sec:results}. We now give our proof of sufficiency, which is independent of~\cite{Randjelovic24} and uses a different construction. The complete proof of
sufficiency will require a careful analysis of distances and angles.
Before going into the details, we outline the ideas and the structure of the
proof.
The proof proceeds in two steps: first, we show how to realize one edge-rooted
in-tree $T$ with root edge $r_0r_1$, in the second step, it is then shown
how to combine the weakly connected components.

\begin{figure}[tbp]
  \centering
  \includegraphics[width=\textwidth]{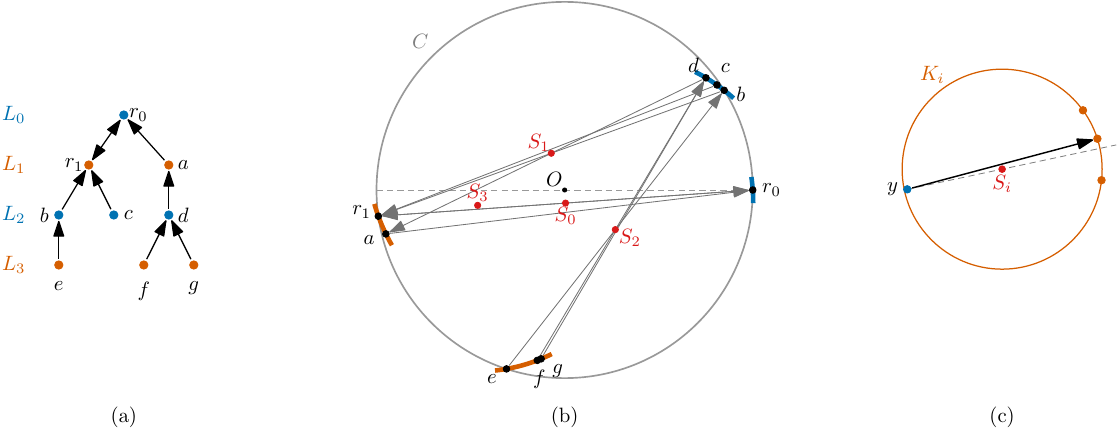}
  \caption{(a) An edge-rooted in-tree, drawn by levels. (b) Its realization,
  with increased $\alpha$ for visualization purposes: level $i$ lies on a short arc of the circle $K_i$
  around the pivot $S_i$, near the anchor $c_i\in C$. Every point has an edge
  to its farthest neighbor. (c) Among the points on $K_i$, the farthest to $y$ is
  the one closest to the point where the sightline from
$y$ through $S_i$ meets $K_i$.}
  \label{fig:unique}
\end{figure}

\subparagraph{Outline for step one.}
We let the $i$-th \emph{level} $L_i$ be the set of vertices of $T$ at distance
$i$ from~$r_0$, see Figure~\ref{fig:unique}(a). Assume that $T$ has $N$ levels
including $L_0=\{r_0\}$.

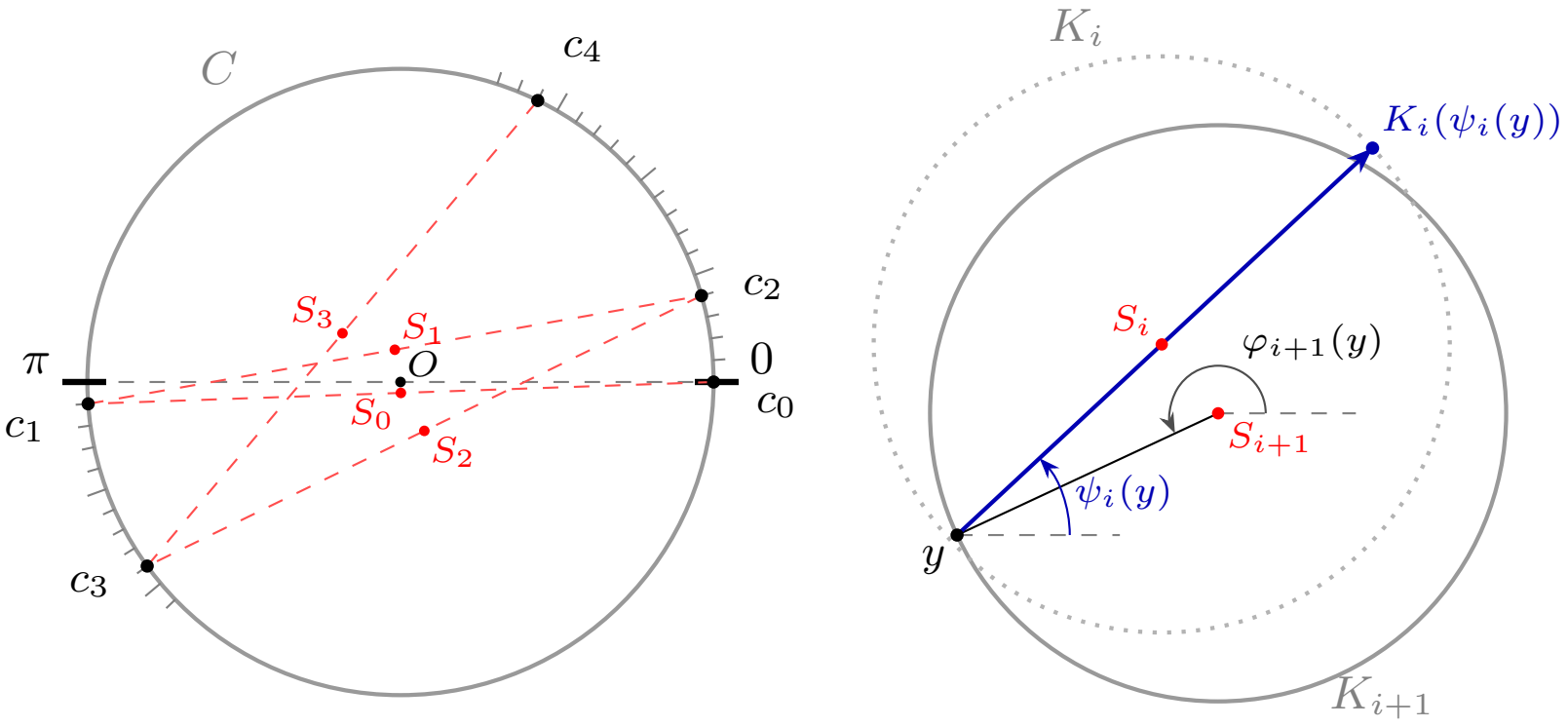
\begin{figure}[tbp]
 \centering
\begin{tikzpicture}[baseline={(0,0)},scale=0.85]
\draw[gray!80,thick] (0,0) circle (2.5);
\node[gray,font=\small] at (120:2.9) {$C$};
\foreach \j in {1,...,18}{\pgfmathsetmacro{\l}{ifthenelse(mod(\j,5)==0,2.66,2.60)}\draw[gray] (4*\j:2.5) -- (4*\j:\l);}
\foreach \j in {1,...,11}{\pgfmathsetmacro{\l}{ifthenelse(mod(\j,5)==0,2.66,2.60)}\draw[gray] (180+4*\j:2.5) -- (180+4*\j:\l);}
\draw[black!50,dashed] (180:2.5) -- (0:2.5);
\draw[black,very thick] (0:2.35) -- (0:2.7);
\draw[black,very thick] (180:2.35) -- (180:2.7);
\node[anchor=south west,font=\small,inner sep=1.5pt] at (0:2.72) {$0$};
\node[anchor=south east,font=\small,inner sep=1.5pt] at (180:2.72) {$\pi$};
\fill (0,0) circle (1.2pt) node[anchor=south west,font=\scriptsize,inner sep=1pt] {$O$};
\draw[red!70,dashed] (2.5000,0.0000) -- (-2.4939,-0.1744);
\fill[red] (0.0030,-0.0872) circle (1.2pt);
\draw[red!70,dashed] (-2.4939,-0.1744) -- (2.4032,0.6891);
\fill[red] (-0.0454,0.2574) circle (1.2pt);
\draw[red!70,dashed] (2.4032,0.6891) -- (-2.0225,-1.4695);
\fill[red] (0.1903,-0.3902) circle (1.2pt);
\draw[red!70,dashed] (-2.0225,-1.4695) -- (1.0959,2.2470);
\fill[red] (-0.4633,0.3888) circle (1.2pt);
\node[red,font=\scriptsize,anchor=north east,inner sep=1pt] at (0.0030,-0.0872) {$S_0$};
\node[red,font=\scriptsize,anchor=south west,inner sep=1pt] at (-0.0454,0.2574) {$S_1$};
\node[red,font=\scriptsize,anchor=north west,inner sep=1pt] at (0.1903,-0.3902) {$S_2$};
\node[red,font=\scriptsize,anchor=south east,inner sep=1pt] at (-0.4633,0.3888) {$S_3$};
\fill (2.5000,0.0000) circle (1.5pt);
\node[font=\footnotesize,anchor=north west,inner sep=2pt] at (2.7500,0.0000) {$c_0$};
\fill (-2.4939,-0.1744) circle (1.5pt);
\node[font=\footnotesize,anchor=north east,inner sep=2pt] at (-2.7433,-0.1918) {$c_1$};
\fill (2.4032,0.6891) circle (1.5pt);
\node[font=\footnotesize,anchor=west,inner sep=2pt] at (2.6435,0.7580) {$c_2$};
\fill (-2.0225,-1.4695) circle (1.5pt);
\node[font=\footnotesize,anchor=east,inner sep=2pt] at (-2.2248,-1.6164) {$c_3$};
\fill (1.0959,2.2470) circle (1.5pt);
\node[font=\footnotesize,anchor=south west,inner sep=2pt] at (1.2055,2.4717) {$c_4$};
\end{tikzpicture}
\hspace{2mm}
\begin{tikzpicture}[baseline={(0,0)},scale=0.85]
\coordinate (Si) at (-0.15,0.30);
\coordinate (Sj) at (0.30,-0.25);
\coordinate (y) at (-1.7845,-1.2220);
\coordinate (P) at (1.5332,1.8674);
\draw[gray!80,thick] (Sj) circle (2.3);
\draw[gray!60,dotted,thick] (Si) circle (2.3);
\node[gray,font=\small] at ($(Sj)+(-60:2.62)$) {$K_{i+1}$};
\node[gray,font=\small] at ($(Si)+(105:2.62)$) {$K_i$};
\draw[black!50,dashed] (Sj) -- ++(0:1.1);
\draw[black] (Sj) -- (y);
\draw[-{Stealth[length=4pt]},black!70] ([shift=(0:0.38)]Sj) arc (0:205:0.38);
\node[font=\scriptsize,anchor=south west,inner sep=1pt] at ($(Sj)+(70:0.40)$) {$\varphi_{i+1}(y)$};
\draw[black!50,dashed] (y) -- ++(0:1.3);
\draw[blue!70!black,thick,-{Stealth[length=5pt]}] (y) -- (P);
\draw[-{Stealth[length=4pt]},blue!70!black] ([shift=(0:0.9)]y) arc (0:42.96:0.9);
\node[blue!70!black,font=\scriptsize,anchor=west,inner sep=1pt] at ($(y)+(21:0.95)$) {$\psi_i(y)$};
\fill[red] (Si) circle (1.4pt);
\node[red,font=\scriptsize,anchor=south east,inner sep=1.5pt] at (Si) {$S_i$};
\fill[red] (Sj) circle (1.4pt);
\node[red,font=\scriptsize,anchor=north west,inner sep=1.5pt] at (Sj) {$S_{i+1}$};
\fill (y) circle (1.5pt);
\node[font=\footnotesize,anchor=north east,inner sep=2pt] at (y) {$y$};
\fill[blue!70!black] (P) circle (1.5pt);
\node[blue!70!black,font=\scriptsize,anchor=south west,inner sep=1.5pt] at (P) {$K_i(\psi_i(y))$};
\end{tikzpicture}
\caption{Left: Anchors and pivots for $h=3$, with increased $\alpha$ for visualization purposes. Left:
 The anchors $c_0,c_2,c_4$ have the offsets
 $0,4\alpha,16\alpha$ from $0$, and $c_1,c_3$ the offsets $\alpha,9\alpha$ from
 $\pi$.
 The pivot $S_i$ (red) is the
 midpoint of the chord $c_ic_{i+1}$ (dashed). Right: A point $y\in K_{i+1}$ (with increased distance between
the pivots). Its angle $\varphi_{i+1}(y)$ is measured about its own pivot
$S_{i+1}$, and its sightline direction $\psi_i(y)$ is the direction of the ray
from $y$ through the previous pivot~$S_i$.
}
 \label{fig:anchors-new}
 \end{figure}

We fix a circle $C$ and define an \emph{anchor} point $c_i\in C$ for each
level $L_i$ such that the angles $\sphericalangle c_{i-1}c_ic_{i+1}$ increase
in size and alternate in orientation. Moreover, these angles are small such
that anchors of even index are contained in a small arc
on $C$ while anchors of odd index belong to the antipodal arc
(see Figure~\ref{fig:anchors-new}, left).

With Lemma~\ref{lem:levels}, we show that if $\rho$ is small enough and
$\|p_i-c_i\|\leq\rho$ for each $i$, then the farthest neighbor graph
of these points is a path with edges $p_i\to p_{i-1}$ and root edge $p_0p_1$.

To place the vertices of level $L_i$ with $i>0$ close to $c_i$, we define a circle $K_i$
whose center~$S_i$ is the midpoint of the segment $c_ic_{i+1}$. See Figure~\ref{fig:unique}(b).
If $P$ is a set of points on $K_i$ close to $c_i$, a point $y$ is
close to $c_{i+1}$, and $s_y$ is the point where the \emph{sightline} from
$y$ through $S_i$ meets $K_i$, then the point of $P$ closest to
$s_y$ is the farthest from $y$. See Figure~\ref{fig:unique}(c).
This allows to place the points level by level
on their \emph{landing arc}s $A_i \subset K_i$ such that each point of
$L_{i+1}$ has as its furthest neighbor its parent in~$L_i$.
The detailed computations are subject to
Lemma~\ref{lem:pivots}, Lemma~\ref{lem:transfer}, and  Lemma~\ref{lem:invariants}.
Finally in Lemma~\ref{lem:root} it is shown that $r_1$ is the unique farthest
neighbor of $r_0$.

\subparagraph{Outline for step two.}
The construction for a single tree places all points close to a pair of
antipodal arcs on $C$. If these arcs are chosen small enough, we can assign each tree component of $G$ an antipodal pair of arcs so that all resulting arcs are pairwise disjoint. Embedding the trees components on these pairs of arcs
makes the edges of their farthest neighbor representations pairwise cross
so that the components do not interfere.

\subparagraph{Step one in more detail.}
We next provide a more detailed description of step one. We specify the required values of all constants and the precise positions of the vertices in the construction. However, since the full proof that our construction is correct is very technical, we defer it to the Appendix, and here we only present an extended summary.

Let $n=|V(T)|$, let $L_i$ be the set of vertices at distance
$i$ from $r_0$ in
$T$,
$h$
be the largest $i$ with
$L_i\ne\emptyset$, and $N=h+1$. So $L_0=\{r_0\}$, $r_1\in L_1$, every vertex
in $L_i$, $i\ge1$, has an edge to its parent in $L_{i-1}$, and $r_0$
has an edge to~$r_1$, see Figure~\ref{fig:unique}(a).

We write $\e(t)=(\cos t,\sin t)$ and fix some small $\alpha = \alpha(N)$ such that
$0<\alpha\le\pi/(100N^2)$.

Let $C$ be the unit circle centered at the origin~$O$. The \emph{anchor} of
level $i$, $0\le i\le N$, is $c_i=\e(\theta_i)$, where $\theta_i=i^2\alpha$
for even $i$ and $\theta_i=\pi+i^2\alpha$ for odd~$i$. Consecutive levels lie
on opposite sides of $C$, and since the offsets $i^2\alpha$ grow
quadratically, the anchor farthest from $c_i$ is $c_{\tau(i)}$, where
$\tau(0)=1$ and $\tau(i)=i-1$ for $i\ge1$ (see Figure~\ref{fig:anchors-new}, left). The next lemma shows that points within distance $\rho$ of the anchors inherit this property, for $\rho=\alpha^2/(10\pi^2)$.

\begin{restatable}[\restateref{lem:levels}]{lemma}{levels}
\label{lem:levels}
Let $0\le i,j\le h$ with $j\ne\tau(i)$, and let $p,p',p''$ be three points such that $\|p-c_i\|\le\rho$,
$\|p'-c_{\tau(i)}\|\le\rho$ and $\|p''-c_j\|\le\rho$. Then
$\|p-p'\|>\|p-p''\|$.
\end{restatable}

Hence, if every point lies within distance $\rho$ of the anchor of its level, then the farthest neighbors of a point of level $i$ lie in level $\tau(i)$. We next show how to determine the precise farthest neighbor within that level.

Let $\beta_i=(2i+1)\alpha/2$, let the \emph{pivot} $S_i$ be the midpoint of
$c_ic_{i+1}$, and let $K_i$ be the circle with center $S_i$ and radius $R_i = \frac{1}{2}\|c_i-c_{i+1}\|$. We write $K_i(\varphi)=S_i+R_i\e(\varphi)$.
Let $\vt_i=\theta_i+\beta_i$.
The next lemma shows a few key properties of $K_i$ and $S_i$.

\begin{restatable}[\restateref{lem:pivots}]{lemma}{pivots}
\label{lem:pivots}
$K_i(\vt_i)=c_i$ and $K_i(\vt_i+\pi)=c_{i+1}$. Moreover,
$S_i=\sin\beta_i\,\e(\vt_i-\frac\pi2)$, so $\|S_i\|\le(i+\frac12)\alpha$, and
$\|K_i(\varphi)-c_i\|\le|\varphi-\vt_i|$.
\end{restatable}

In particular, because $c_i$ and $c_{i+1}$ form a diameter of $K_i$, they sit as opposite endpoints on $K_i$ at angles $\vt_i$ and $\vt_i+\pi$. From $\|S_i\|\le(i+\frac12)\alpha$, we derive that $S_i$ lies very close to the center of $C$, see Figure~\ref{fig:anchors-new} (left).

Level $i\ge1$ is placed on a small portion of $K_i$ called the \emph{landing arc}
$A_i=\{K_i(\varphi):\vt_i\le\varphi\le\vt_i+\rho\}$. See Figure~\ref{fig:unique}(b). Since
$\|K_i(\varphi)-c_i\|\le|\varphi-\vt_i|$ (Lemma~\ref{lem:pivots}), all points
of~$A_i$ are within distance~$\rho$ of~$c_i$ and Lemma~\ref{lem:levels} can be applied to them.

For $y\in K_{i+1}$, let
$\varphi_{i+1}(y)=\arg(y-S_{i+1})$ be its angle about its own pivot, and
$\psi_i(y)=\arg(S_i-y)$ be its \emph{sightline direction} through the previous pivot. See Figure~\ref{fig:anchors-new} (right). It is not difficult to see that, if $y\in A_{i+1}$, among all points on $A_i$, the farthest from $y$ is the one whose
angle about $S_i$ is closest to $\psi_i(y)$. See Figure~\ref{fig:unique}(c). If we assume that points on $A_i$ are placed, this observation imposes some restrictions on the possible placements of $y$ on $A_{i+1}$. The next lemma shows that these restrictions can be satisfied, i.e., each child can be placed to point at its parent, while staying near its anchor. This is proved by analyzing in which way moving a point along its own level's arc changes its sightline: Because consecutive pivots $S_i$ and $S_{i+1}$ are close to each other compared to the radius of $K_{i+1}$, rotating along $A_{i+1}$ turns the sightline direction $\psi_i$ smoothly and almost one-to-one across the previous level's arc. Consequently, every target sightline angle $\psi$ is realized by a unique point $Y_{i+1}(\psi) \in A_{i+1}$, and the angle between two sightlines is closely related to the angle between the corresponding points on $K_{i+1}$.

\begin{restatable}[\restateref{lem:transfer}]{lemma}{transfer}
\label{lem:transfer}
Let $1\le i\le h-1$ and $\lambda=1-3N^2\alpha^2$. On $A_{i+1}$, the
direction $\psi_i$ is a function of $\varphi_{i+1}$ with derivative in
$[\lambda,1)$. Hence for every $\psi\in[\vt_i,\vt_i+\lambda\rho]$ there is a
unique point $Y_{i+1}(\psi)\in K_{i+1}$ with $\psi_i(Y_{i+1}(\psi))=\psi$; it
lies on $A_{i+1}$, and for $\vt_i\le\psi<\psi'\le\vt_i+\lambda\rho$,
\[
  \psi'-\psi\le\varphi_{i+1}(Y_{i+1}(\psi'))-\varphi_{i+1}(Y_{i+1}(\psi))
  \le(\psi'-\psi)/\lambda .
\]
\end{restatable}

We now have the main necessary ingredients of the construction and can proceed to describe the precise positions of the points. We place the vertices level by level.

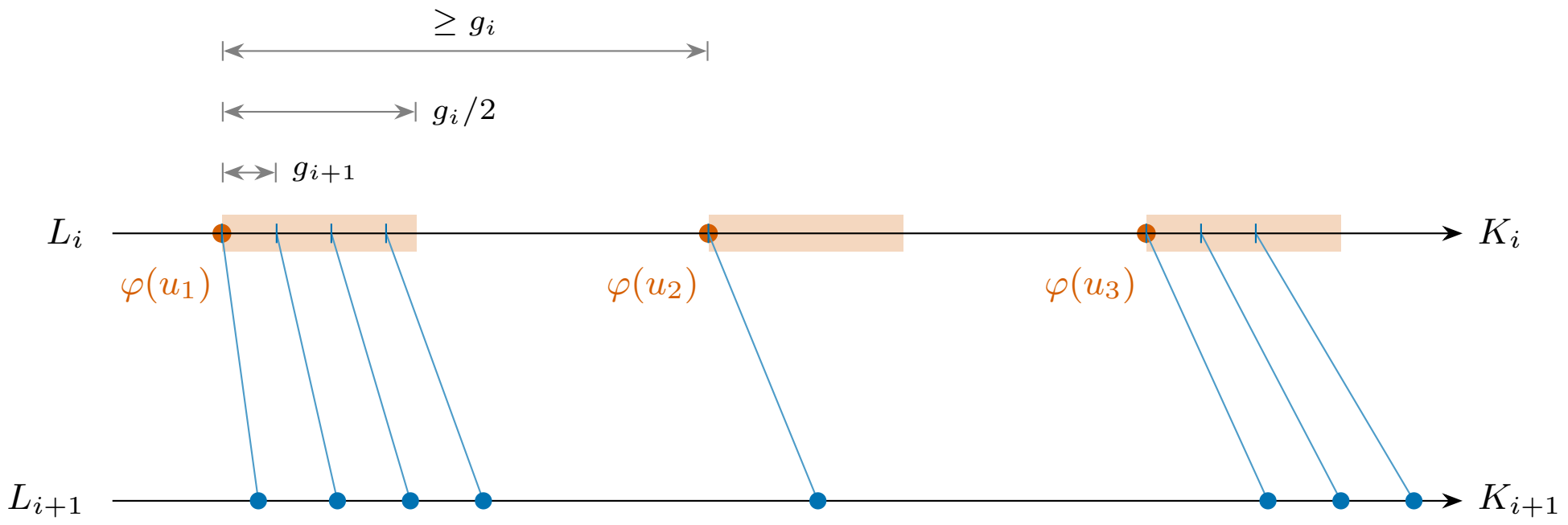
\begin{figure}[tbp]
\centering
\begin{tikzpicture}[>=Stealth,x=1cm,y=1cm]
\foreach \x/\nm in {0.6/u_1, 4.6/u_2, 8.2/u_3}{
  \fill[level1!25] (\x,2.05) rectangle ({\x+1.6},2.35);
  \fill[level1] (\x,2.2) circle (2.2pt);
  \node[level1,font=\footnotesize,anchor=north east,inner sep=2pt] at (\x,2.0) {$\varphi(\nm)$};
}
\draw[->] (-0.3,2.2) -- (10.8,2.2) node[right,font=\footnotesize] {$K_i$};
\draw[->] (-0.3,0) -- (10.8,0) node[right,font=\footnotesize] {$K_{i+1}$};
\node[font=\footnotesize,anchor=east] at (-0.4,2.2) {$L_i$};
\node[font=\footnotesize,anchor=east] at (-0.4,0) {$L_{i+1}$};
\draw[|<->|,gray] (0.6,3.2) -- (2.2,3.2) node[pos=1,black,right,font=\scriptsize] {$g_i/2$};
\draw[|<->|,gray] (0.6,2.7) -- (1.05,2.7) node[pos=1,black,right,font=\scriptsize] {$g_{i+1}$};
\draw[|<->|,gray] (0.6,3.7) -- (4.6,3.7) node[midway,black,above,font=\scriptsize] {$\ge g_i$};
\foreach \a/\b in {0.6/0.9, 1.05/1.55, 1.5/2.15, 1.95/2.75, 4.6/5.5, 8.2/9.2, 8.65/9.8, 9.1/10.4}{
  \draw[level0!70,thin] (\a,2.2) -- (\b,0);
  \draw[level0] (\a,2.12) -- (\a,2.28);
  \fill[level0] (\b,0) circle (2pt);
}
\end{tikzpicture}
\caption{The placement of level $i+1$, schematically and not to scale. Top:
the angles $\varphi(u)$ of the points of $L_i$ about $S_i$, which are at
least $g_i$ apart. The children of $u$ receive the sightline directions
$\varphi(u)+l\,g_{i+1}$, $l=0,1,\dots$, all inside the window
$[\varphi(u),\varphi(u)+g_i/2)$ (shaded), which is closer to $\varphi(u)$
than to the angle of any other point of $L_i$. Bottom: the resulting angles
about $S_{i+1}$; by Lemma~\ref{lem:transfer}, their order is kept and their
differences do not shrink.}
\label{fig:fan-new}
\end{figure}

Let $\delta=\rho/(2n)$, $g_1=\delta$ and $g_{i+1}=g_i/(2n)$. Put
$p_{r_0}=c_0$, and put the vertices $v_0=r_1,v_1,\dots$ of $L_1$ at
$p_{v_l}=K_1(\vt_1+l\delta)$. Let $\varphi(v)$ be the angle of $p_v$ about
the pivot of its level. For $1\le i\le h-1$ and $u\in L_i$ with children
$w_0,w_1,\dots$, put $p_{w_l}=Y_{i+1}(\varphi(u)+l\,g_{i+1})$.
So, for the first child of $u$, the ray with origin at that point passing through $S_i$ contains $p_u$, i.e., its sightline direction is exactly the angle of $u$ about $S_i$. The other children
fan out in tiny steps. See Figure~\ref{fig:fan-new}.

The next lemma verifies that this placement maintains three key invariants across all levels $1 \le i \le h$.

\begin{restatable}[\restateref{lem:invariants}]{lemma}{invariants}
\label{lem:invariants}
For $1\le i\le h$, the following holds:
\begin{itemize}
\item[(i)] $0\le\varphi(v)-\vt_i\le0.51\rho$ for $v\in L_i$;
\item[(ii)] $|\varphi(v)-\varphi(v')|\ge g_i$ for distinct $v,v'\in L_i$;
\item[(iii)] if $i\ge2$ and $u$ is the parent of $v\in L_i$, then
$0\le\psi_{i-1}(p_v)-\varphi(u)<g_{i-1}/2$.
\end{itemize}
\end{restatable}

Indeed, by Lemma~\ref{lem:invariants}(i), every vertex in $L_i$ stays inside the landing arc $A_i$ and within distance $\rho$ of $c_i$. Consequently, all target sightlines stay inside the valid domain of $Y_{i+1}$ and the farthest neighbor of  every vertex in $L_i$ lies in level $\tau(i)$. By Lemma~\ref{lem:invariants}(ii), distinct vertices in $L_i$ are separated on $K_i$ by an angle of at least $g_i$, so their positions are distinct. This part also ensures that parents are  ``far enough"; together with Lemma~\ref{lem:invariants}(iii) (each child's sightline direction stays within less than $g_{i-1}/2$ of its parent's angle about $S_{i-1}$), it proves that each child points to its parent.

Finally, the root needs a separate argument because there is no pivot before level~0.

\begin{restatable}[\restateref{lem:root}]{lemma}{root}
\label{lem:root}
The unique farthest neighbor of~$r_0$ is~$r_1$.
\end{restatable}

This completes the outline of step one. The complete proof can be found in the Appendix.

\section{Proof of Theorem~\ref{thm:general}}\label{sec:proof-general}

For necessity, we show that a directed cycle of length at least~3 is an odd
star of diameters, so all points lie in the Reuleaux polygon spanned by it.
In this polygon, only the vertices can be farthest points, and the remaining
points are classified by the farthest-point Voronoi diagram of the vertices.
For sufficiency, we deform a regular polygon so that its farthest-point
Delaunay subdivision becomes the prescribed dissection, and we place the
hairs on its Voronoi diagram.

For a finite set $P$, let $D(p)=\max_{q\in P}\|p-q\|$ be the \emph{farthest
distance} of $p\in P$. The following lemma is used throughout.

\begin{lemma}\label{lem:crossing}
Let $P\subset\R^2$ be finite.
\begin{enumerate}[(a)]%
\item Every farthest neighbor is a vertex of $\conv P$. If $p\to q$, then
  $D(q)\ge D(p)$, with equality if and only if $q\to p$.
\item If $p\to q$ for a vertex $p$ of $\conv P$, and $x\to x'\to x$, then
  the segments $pq$ and $xx'$ intersect. In particular, any two bidirected
  edges intersect.
\end{enumerate}
\end{lemma}

\begin{proof}
(a) A point of $P$ that is not a vertex of $\conv P$ is contained in the convex hull of three vertices of $\conv P$, and $\|p-\cdot\|^2$ is strictly convex. Moreover,
$D(q)\ge\|qp\|=D(p)$, with equality if and only if $p$ is a farthest neighbor
of~$q$. (b) Otherwise, by~(a), the four points are distinct and in convex
position, and $pq$ and $xx'$ are opposite sides of a convex quadrilateral,
whose diagonals are longer in total than these two sides. If the cyclic order
is $p,q,x',x$, the diagonals satisfy $\|px'\|\le\|pq\|$ and
$\|xq\|\le\|xx'\|$, since $q$ and $x'$ are farthest neighbors of $p$ and~$x$; the
order $p,q,x,x'$ is symmetric, using $x'\to x$.
\end{proof}

We also recall the farthest-point Voronoi diagram~\cite{AKL13}. For a
finite set $V$ and $x\in\R^2$, let $S_V(x)$ be the set of points of $V$
farthest from~$x$.

\begin{lemma}\label{lem:voronoi}
Let $V$ be finite and in convex position. Then there is a dissection of
$\conv V$ with vertex set $V$, the \emph{farthest-point Delaunay
subdivision}, such that the sets $S_V(x)$, $x\in\R^2$, are exactly its
vertices, the endpoints of its segments and the vertex sets of its regions. For a region $F$
there is exactly one $x$ with $S_V(x)=F$, the \emph{Voronoi vertex} of~$F$.
For a segment $\{p,q\}$, the set of all $x$ with $S_V(x)=\{p,q\}$ is an open
segment or ray, shared between the Voronoi regions
of $p$ and~$q$. For $p\in V$, the set of all $x$ with
$S_V(x)=\{p\}$ is a nonempty open convex set, whose closure contains the
Voronoi vertices of the regions containing~$p$.
\end{lemma}

\begin{proof}
With $\hat p=(p,\|p\|^2)$ we have
$\|x-p\|^2=\|x\|^2+\langle(-2x,1),\hat p\rangle$. So $S_V(x)$ is the set of
those $p$ for which $\hat p$ maximizes the linear function
$\langle(-2x,1),\cdot\rangle$ over $\hat V=\{\hat p:p\in V\}$, that is, the
face of $\conv\hat V$ in the direction $(-2x,1)$. These directions are
exactly the upward directions, so the sets $S_V(x)$ are the vertex sets of
the upper faces of $\conv\hat V$, and the set of $x$ belonging to a face is
the relatively open normal cone of the face, cut with the plane of
directions with last coordinate~1. It is a point for a facet, an open segment
or ray for an edge, and an open convex region for a vertex, with the stated
incidences. The lifted points lie on a paraboloid and $V$ is in convex
position, so every $\hat p$ is a vertex of the upper hull, and the
projections of the upper faces form a dissection of $\conv V$ with vertex
set~$V$.
\end{proof}

\subparagraph{Necessity.}
Let $\FN(P)$ contain a directed cycle $Z$ of length at least~3. By
Lemma~\ref{lem:crossing}(a), $D$ is constant on $Z$, say equal to $d$, all
edges of $Z$ are bidirected, and their endpoints are vertices of $\conv P$. By
Lemma~\ref{lem:crossing}(b), the edges of $Z$ pairwise intersect.

\begin{lemma}\label{lem:star}
Let $Z$ be a cycle through $m\ge3$ points $w_0,\dots,w_{m-1}$ in convex
position, in this cyclic order, whose edges pairwise intersect. Then
$m=2k+1$ is odd, the edges of $Z$ are $w_iw_{i+k}$, $i\in\Zm$, and every
segment $w_iw_j$ with $j\notin\{i-k,i+k\}$ is disjoint from some edge of~$Z$.
\end{lemma}

\begin{proof}
Let $w_aw_b$ be an edge of $Z$, and let $w_b,x_1,\dots,x_{m-2},w_a$ be the
rest of~$Z$. Each edge $x_jx_{j+1}$ avoids $w_a,w_b$ and intersects
$w_aw_b$, so $x_j$ and $x_{j+1}$ lie on different sides of the line
$w_aw_b$. Hence the two sides contain $\lceil\frac{m-2}2\rceil$ and
$\lfloor\frac{m-2}2\rfloor$ vertices. If $m$ were even, every edge would join
two opposite vertices $w_a,w_{a+m/2}$, and $Z$ would close after two steps.
So $m=2k+1$, and every edge joins $w_a$ with $w_{a\pm k}$; as every vertex has
degree~2 in $Z$, the edges are the $w_aw_{a+k}$. Finally, if $j=i+a$ with
$1\le a\le k-1$, then the endpoints of the edge $w_{i+a+1}w_{i+a+1+k}$ lie
strictly between $w_j$ and $w_i$ in the cyclic order, so it is disjoint from
$w_iw_j$. The case $j=i-a$ is symmetric.
\end{proof}

We label the vertices of $Z$ by $v_0,\dots,v_{m-1}$ in their cyclic order
along $\conv P$; by Lemma~\ref{lem:star}, $Z$ consists of the bidirected edges
$v_i\leftrightarrow v_{i+k}$. If $j\notin\{i\pm k\}$, then $\|v_iv_j\|<d$, as
otherwise $v_i\leftrightarrow v_j$ would be a bidirected edge disjoint from an
edge of~$Z$. Every point of $P$ is within distance $d$ of all $v_i$, so $P$
lies in $R=\bigcap_i\B(v_i,d)$, where $\B(x,d)$ is the closed disk of radius
$d$ around~$x$.

\begin{lemma}\label{lem:reuleaux}
Let $v_0,\dots,v_{m-1}$, $m=2k+1$, be in convex position in this cyclic
order, with $\|v_iv_{i+k}\|=d$ for all $i$ and $\|v_iv_j\|<d$ for all other
pairs. Then $R=\bigcap_i\B(v_i,d)$ is a Reuleaux polygon of width $d$,
bounded by the arcs $\Gamma_i\subset\partial\B(v_i,d)$ from $v_{i+k}$ to
$v_{i+k+1}$. For $x\in R$ and $y\in R\setminus\{v_0,\dots,v_{m-1}\}$, we have
$\|x-y\|\le\max_j\|x-v_j\|$, with equality only if $x=v_i$ and $y\in\Gamma_i$
for some~$i$.
\end{lemma}

\begin{proof}
The fact that $R$ is a Reuleaux polygon of width $d$ bounded by the arcs $\Gamma_i$ is
classical, see e.g.~\cite{MMO19}; in particular, $R$ has diameter~$d$. Let
$x\in R$. If $y\ne x$ is an interior point of $R$, then $y+t(y-x)\in R$ is
farther from $x$ for small $t>0$; so the maximum of $\|x-\cdot\|$ over $R$ is
attained only on the boundary. Let $y=v_i+d\,\e(\varphi)$ (where, as in Section~\ref{sec:proof-unique}, $\e(\varphi)=(\cos\varphi,\sin\varphi)$ is the unit vector with polar angle~$\varphi$, so $\varphi$ is the angle of~$y$ about~$v_i$) be in the relative
interior of $\Gamma_i$. Then
$\|x-y\|^2=\|(x-v_i)-d\,\e(\varphi)\|^2=\|x-v_i\|^2+d^2-2d\langle x-v_i,\e(\varphi)\rangle$. If $x=v_i$,
this is $d^2$. Otherwise, on the arc $\Gamma_i$ (of angular size less than
$\pi$), this function of $\varphi$ has an interior local maximum only if
$\e(\varphi)$ points from $x$ through $v_i$. To see this, write $x-v_i=r\,\e(\varphi_x)$ with $r=\|x-v_i\|>0$; then $\langle x-v_i,\e(\varphi)\rangle=r\cos(\varphi-\varphi_x)$, so the function equals $\|x-v_i\|^2+d^2-2dr\cos(\varphi-\varphi_x)$. Its derivative $2dr\sin(\varphi-\varphi_x)$ vanishes only for $\varphi\equiv\varphi_x$, a minimum, and for $\varphi\equiv\varphi_x+\pi$, a maximum. An interior local maximum on the arc is a critical point, so it must be $\varphi\equiv\varphi_x+\pi$, that is, $\e(\varphi)=(v_i-x)/\|v_i-x\|$, the direction from $x$ through~$v_i$). But then
$\|x-y\|=\|x-v_i\|+d>d$, which is impossible. So $\|x-y\|$ is less than its
value at $v_{i+k}$ or at $v_{i+k+1}$.
\end{proof}

The points of $P$ other than $v_0,\dots,v_{m-1}$ are the \emph{hairs}. By
Lemma~\ref{lem:reuleaux}, the out-neighbors of a hair $w$ are the core
vertices farthest from~$w$. A core vertex $v_i$ has $D(v_i)=d$, so its
out-neighbors are $v_{i\pm k}$ and the hairs on~$\Gamma_i$. By Lemma~\ref{lem:reuleaux} with $x=v_j$, a hair on
$\Gamma_i$ has distance less than $d$ from all $v_j$, $j\ne i$, so it is a
mutual hair at~$v_i$. This proves (H1) and (H4). For every other hair $w$,
the out-neighbors are the set $S_V(w)$ for the core $V=\{v_0,\dots,v_{m-1}\}$.
By Lemma~\ref{lem:voronoi}, it is a single core vertex, a segment, or a region
of the farthest-point Delaunay subdivision of the core, which is a dissection
$\mathcal D$ of $Q_m$ in our labeling. This proves (H2), and (H3) holds
because a region has only one Voronoi vertex. So $\FN(P)$ is $\mathcal D$-hairy.

\begin{figure}[tbp]
  \centering
  \includegraphics{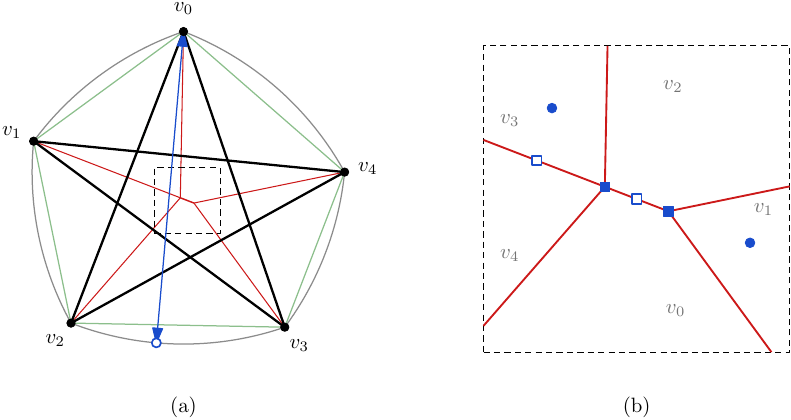}
  \caption{(a) A core with $m=5$ and the Reuleaux polygon $R$ (gray arcs),
  the dissection is the pentagon $v_0v_1v_2v_3v_4$ divided by the diagonal $v_0v_2$ into the regions $\{0,1,2\}$ and $\{0,2,3,4\}$, its farthest-point
  Voronoi diagram (red), and a mutual hair at $v_0$. (b) The framed part of
  (a), magnified: each Voronoi region is labelled by its farthest core
  vertex. Filled squares are region hairs, empty squares segment hairs, and
  disks leaf hairs.
  }
  \label{fig:reuleaux}
\end{figure}

\subparagraph{Sufficiency.}
Let $G$ be $\mathcal D$-hairy. The main step is to realize the core.

\begin{lemma}\label{lem:core}
Let $v_0^\circ,\dots,v_{m-1}^\circ$, $m=2k+1$, be the vertices of a regular
$m$-gon in cyclic order with $\|v_i^\circ v_{i+k}^\circ\|=1$. For every
dissection $\mathcal D$ of $Q_m$ and every $\eta>0$, there are points
$v_0,\dots,v_{m-1}$ with $\|v_i-v_i^\circ\|<\eta$ and $\|v_iv_{i+k}\|=1$
for all $i$, whose farthest-point Delaunay subdivision is~$\mathcal D$.
\end{lemma}

\begin{proof}
We may assume $v_i^\circ=\rho_m\e(2\pi i/m)$ with
$\rho_m=1/(2\cos\frac\pi{2m})$. Let $s$ be the number of diagonals of
$\mathcal D$. For $X=(X_0,\dots,X_{m-1})\in(\R^2)^m$, we consider the $m$
equations $\|X_i-X_{i+k}\|^2=1$ and, for each region with vertices
$i_1,\dots,i_r$, $r\ge4$, the $r-3$ equations
$\det(\hat X_{i_1},\hat X_{i_2},\hat X_{i_3},\hat X_{i_l})=0$, $4\le l\le r$,
where $\hat X=(X,\|X\|^2,1)$; they state that the vertices of the region are
cocircular. The $s+1$ regions formed by $s$ diagonals have $m+2s$ sides in total, so there are
$m+(m+2s)-3(s+1)=2m-s-3$ equations, and let
$V^\circ=(v_0^\circ,\dots,v_{m-1}^\circ)$ be a solution.

The differential at $V^\circ$ is surjective. Write a tangent vector as
$V_i=a_i\e_i+b_i\e_i^\perp$ with $\e_i=\e(2\pi i/m)$. The linearized distance
equations are $\langle v_{i+k}^\circ-v_i^\circ,V_{i+k}-V_i\rangle=0$. As
$v_{i+k}^\circ-v_i^\circ$ is a chord of the circumcircle subtending the angle
$\pi-\frac\pi m$, this reads $b_{i+k}-b_i=-\cot\frac\pi{2m}(a_i+a_{i+k})$. Since
$i\mapsto i+k$ is a cyclic permutation of $\Zm$, they are solvable if and only
if $\sum_ia_i=0$, and then the $b_i$ are unique up to a common constant. The
lifts of the $v_i^\circ$ lie in the plane $z=\rho_m^2$, so the linearized
cocircularity equations depend only on the height changes $w_i=2\rho_ma_i$,
and they say that $w$ is affine on every region. These $w$ form a space of
dimension $3+s$, because the dual graph of $\mathcal D$ is a tree and crossing
a diagonal adds one degree of freedom; $\sum_iw_i=0$ cuts it down to $s+2$.
So the kernel has dimension $s+3$, and the rank is $2m-s-3$.

Let $G\colon(\R^2)^m\to\R^{2m-s-3}$ be the polynomial map formed by
the functions $\|X_i-X_{i+k}\|^2-1$ and the above determinants $\det(\hat X_{i_1},\hat X_{i_2},\hat X_{i_3},\hat X_{i_l})$, $4\le l\le r$. Since
$G(V^\circ)=0$ and $dG_{V^\circ}$ is surjective, the regular level set
theorem (see, e.g.,~\cite{Lee13})
implies that near $V^\circ$ the solutions form a smooth manifold with tangent
space $\ker dG_{V^\circ}$ at~$V^\circ$. So every kernel vector is the velocity
at $t=0$ of a smooth curve $X(t)$ of solutions with $X(0)=V^\circ$, and for
small~$t$ with small absolute value, the points $X_i(t)$ stay in convex position in this order, no
three are collinear, and $\|X_i(t)-v_i^\circ\|<\eta$.

We choose the kernel vector as follows. For each diagonal $\delta$ of
$\mathcal D$, let $\ell_\delta$ be an affine function vanishing on~$\delta$,
and let $\varphi=\sum_\delta\min\{0,\ell_\delta\}$. The line of $\delta$ meets
$\conv V^\circ$ only in~$\delta$, as no three vertices are collinear, so every
region $F$ lies on one side of it, and on $F$ the term $\min\{0,\ell_\delta\}$
equals one of its \emph{branches} $0$ or~$\ell_\delta$. The sum $\Phi_F$ of
these branches is affine, agrees with $\varphi$ on~$F$, and $\Phi_F-\varphi$
is a sum of nonnegative terms, one per diagonal. Moreover,
$\Phi_F(v_j^\circ)>\varphi(v_j^\circ)$ for $j\notin F$: the line of some side
of $F$ strictly separates $v_j^\circ$ from~$F$, and this side is a
diagonal~$\delta$. The branch of $\delta$ used on
$F$ is the smaller one on the side of~$F$, hence the strictly larger one at
$v_j^\circ$, so the term of $\delta$ is positive there.

The values $w_i=\varphi(v_i^\circ)-\bar\varphi$, where $\bar\varphi$ is the
mean of the $\varphi(v_j^\circ)$, sum to zero and are affine on every region.
So, by the kernel computation above, $\ker dG_{V^\circ}$ contains a vector $V$ with radial components $a_i=w_i/(2\rho_m)$, whose tangential components $b_i$
solve the linearized distance equations. Let $X(t)$ be the curve of solutions
with $X(0)=V^\circ$ and $X'(0)=V$. Then $w_i$ is the \emph{height change} of
$X_i$, that is, the vertical velocity of its lift $(X_i(t),\|X_i(t)\|^2)$:
$\frac{d}{dt}\|X_i(t)\|^2\big|_{t=0}=2\langle v_i^\circ,V_i\rangle=2\rho_ma_i=w_i$.

For a region~$F$, the points $X_i(t)$, $i\in F$, lie on a circle
$\|x-c\|^2=\gamma+\|c\|^2$, where $c=c_F(t)$ and $\gamma=\gamma_F(t)$ are
determined by three of these points and depend smoothly on~$t$. So their lifts
lie on the plane $z=A_F(t,x)=2\langle c,x\rangle+\gamma$, and a point $x$ lies
inside the circle if and only if $\|x\|^2<A_F(t,x)$. As $A_F(0,\cdot)=\rho_m^2$
is constant, differentiating $A_F(t,X_i(t))=\|X_i(t)\|^2$ at $t=0$ gives
$\partial_tA_F(0,v_i^\circ)=w_i$ for $i\in F$, so
$\partial_tA_F(0,\cdot)=\Phi_F-\bar\varphi$. Hence for $j\notin F$, the function
$\Delta_j(t)=A_F(t,X_j(t))-\|X_j(t)\|^2$ satisfies $\Delta_j(0)=0$ and
$\Delta_j'(0)=\Phi_F(v_j^\circ)-\varphi(v_j^\circ)>0$, so $X_j(t)$ lies strictly
inside the circle of $F$ for small $t>0$. We fix such a $t$ for all of the
finitely many pairs $(F,j)$ and put $v_i=X_i(t)$. For every region $F$ of
$\mathcal D$, the center of its circle then has exactly the points $v_i$,
$i\in F$, as farthest points, so $F$ is a region of the farthest-point Delaunay
subdivision of the $v_i$ (Lemma~\ref{lem:voronoi}). As the regions of
$\mathcal D$ cover the convex hull, this subdivision is~$\mathcal D$.
\end{proof}

We place the core as in Lemma~\ref{lem:core} with small $\eta$. By
continuity, $\|v_iv_j\|<1$ whenever $j\notin\{i\pm k\}$, so
Lemma~\ref{lem:reuleaux} applies with $d=1$. As $\eta\to0$, for every region
$F$ the circle through the points $v_i$, $i\in F$, converges to the
circumcircle of the regular $m$-gon, since three of these points converge to
three distinct points of that circle. So all Voronoi vertices of the core are
close to the center of the $m$-gon, and hence in the interior of~$R$. By
Lemma~\ref{lem:voronoi}, every Voronoi edge ends at a Voronoi vertex, and the
closure of the region of each core vertex contains a Voronoi vertex.

Next, we place
the region hair for $F$ at the Voronoi vertex of~$F$, the segment hairs for
$\{i,j\}$ at distinct points of the Voronoi edge of $\{v_i,v_j\}$ close to
one of its endpoints, the leaf hairs of $v_i$ at distinct points of the
region of $v_i$ close to a Voronoi vertex, and the mutual hairs of $v_i$ at
distinct points in the relative interior of~$\Gamma_i$
(Figure~\ref{fig:reuleaux}). So all hairs except the mutual hairs lie in the
interior of~$R$.

We check the farthest neighbors using Lemma~\ref{lem:reuleaux}. A core vertex
$v_i$ has the farthest distance~1, attained exactly at $v_{i\pm k}$ and at the
points of $P$ on $\Gamma_i$, which are the mutual hairs of~$v_i$. For a hair
$w$, all other hairs are strictly closer to $w$ than its farthest core
vertex, so its out-neighbors are the core vertices $S_V(w)$, which are the
prescribed ones by Lemma~\ref{lem:voronoi} and the choice of~$w$; for a
mutual hair on $\Gamma_i$, this is $\{v_i\}$. In particular, no hair has an
incoming edge except the mutual hairs, each from its own core vertex. So
$\FN(P)=G$, which proves Theorem~\ref{thm:general}.\qed

\section{Discussion}\label{sec:discussion}

We characterized the farthest-neighbor graphs that contain a directed cycle of length at least~3, and gave an independent, explicit proof of Ranđelović's characterization for unique farthest neighbors~\cite{Randjelovic24}.
The main open problem is the remaining
case of point sets with ties but without %
a cycle of length greater than 2
(Section~\ref{sec:results}). We mention some further directions.
\subparagraph{Higher dimensions.}
The argument of Section~\ref{sec:results} for unique farthest neighbors does
not depend on the dimension, and a planar realization is also a realization
in~$\R^d$. Hence Theorem~\ref{thm:unique} holds in every dimension $d\ge2$.
With ties, the situation changes. The vertices of a regular simplex in
$\R^d$ realize the complete bidirected graph on $d+1$ vertices, which has
directed cycles of every length from $2$ to $d+1$, including even ones, so
Theorem~\ref{thm:general} has no direct analogue. Already in $\R^3$, a set of
$n$ points can have $2n-2$ diameter pairs~\cite{PA95}, instead
of at most $n$ in the plane. A characterization of the farthest-neighbor
graphs in $\R^3$ is open.
\subparagraph{Computational complexity.}
Theorem~\ref{thm:unique} gives a linear-time recognition algorithm for graphs
with out-degree~1. Theorem~\ref{thm:general} also gives a polynomial-time algorithm for graphs with a directed cycle of length at least~3: the core
and its labels are determined by the long cycle, and it remains to check
(H1)--(H4) and that the prescribed segments and regions fit into a single
dissection of~$Q_m$, which amounts to a test for crossings. The complexity of
recognizing farthest-neighbor graphs in general remains open, as does the
remaining case. A~different question is how to compute a realization. The
construction of Section~\ref{sec:proof-unique} is explicit and computes the
points one by one, using square roots and trigonometric functions. The
realization of the core in Lemma~\ref{lem:core}, however, relies on the
implicit function theorem. An explicit construction, and the precision it
requires, are open.
\subparagraph{Integer coordinates.}
All comparisons in the construction of Section~\ref{sec:proof-unique} are
strict, so it can be rounded and scaled to a point set with integer
coordinates. As the gaps $g_i$ decrease exponentially with the level, these
coordinates may be exponentially large, although their bit size is
polynomial. Does every edge-rooted in-tree have a realization with integer
coordinates of polynomial size? With ties, integer coordinates are much more
restrictive. The
hairy-dissection graphs cannot be realized with integer coordinates because there is no equilateral odd cycle with integer coordinates, see \cite{IinoSakiyama} for instance. Which graphs have a farthest neighbor realization for a point set with integer coordinates? More
generally, how well can a farthest-neighbor graph be approximated by the
farthest-neighbor graph of a point set with integer coordinates, for example
in terms of the number of edges in which they differ?

\bibliographystyle{plainurl}

\bibliography{arXiv-Farthest_Neighbor_Graphs}

\section*{AI Statement}
The authors used the AI assistants {\tt ChatGPT} and {\tt Claude} in the work
on our proof of Theorem~\ref{thm:unique} and on our main result, Theorem~\ref{thm:general}. The AI
tools could not prove these theorems on their own. The overall approach for
each theorem was developed by the authors, who then broke the proofs down
into a sequence of small, well-defined steps; the AI tools helped to work out
the details of these steps, such as individual estimates and calculations. All
AI-generated content was checked and edited by the authors, who take full responsibility for the correctness of the results and for the paper.

\appendix
\inappendixtrue

\section{Full proof of Theorem~\ref{thm:unique}}\label{sec:proof-unique-app}

Necessity was shown in Section~\ref{sec:results}. For sufficiency, we first show how to
realize one edge-rooted in-tree $T$ with root edge $r_0r_1$, and then show how to combine
the weakly connected components.

\begin{figure}[tbp]
  \centering
  \includegraphics[width=\textwidth]{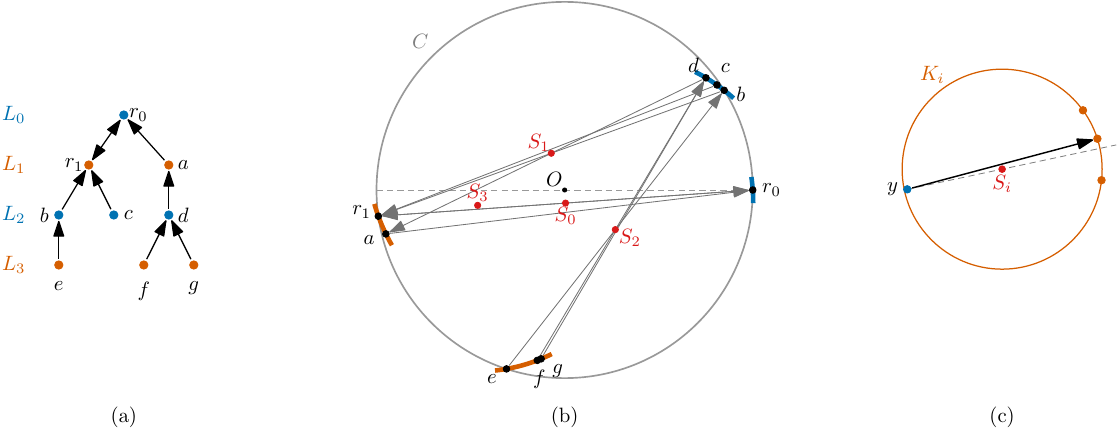}
  \caption{(a) An edge-rooted in-tree, drawn by levels. (b) Its realization,
  with increased $\alpha$ for visualization purposes: level $i$ lies on a short arc of the circle $K_i$
  around the pivot $S_i$, near the anchor $c_i\in C$. Every point has an edge
  to its farthest neighbor. (c) Among the points on $K_i$, the farthest to $y$ is
  the one closest to the intersection of $K_i$ and the ray with origin at $y$ through $S_i$.}
  \label{fig:unique-app}
\end{figure}

Let $n=|V(T)|$, let $L_i$ be the set of vertices at distance
$i$ from $r_0$ in
$T$,
$h$
be the largest $i$ with
$L_i\ne\emptyset$, and $N=h+1$. So $L_0=\{r_0\}$, $r_1\in L_1$, every vertex
in $L_i$, $i\ge1$, has an edge to its parent in $L_{i-1}$, and $r_0$
has an edge to~$r_1$, see Figure~\ref{fig:unique-app}(a). We write $\e(t)=(\cos t,\sin t)$ and fix
$0<\alpha\le\pi/(100N^2)$, so that $N^2\alpha\le\pi/100$ and
$3N^3\alpha^2<0.003$.

\subparagraph{Idea.}
All points lie close to a fixed circle $C$. The points of level $i$ lie close to a point $c_i$ of~$C$, and
consecutive levels lie on opposite sides of~$C$. See Figure~\ref{fig:unique-app}(b).
Within level $i$, the points lie on a circle
$K_i$ whose center $S_i$, the \emph{pivot}, is close to the center of~$C$. Among all these points, the farthest from a fixed point $y$ of level $i+1$  is the one
closest to the intersection between $K_i$ and the ray with origin at $y$ through $S_i$. See Figure~\ref{fig:unique-app}(c).

\begin{figure}[tbp]
\centering
\begin{tikzpicture}[baseline={(0,0)},scale=0.85]
\draw[gray!80,thick] (0,0) circle (2.5);
\node[gray,font=\small] at (120:2.9) {$C$};
\foreach \j in {1,...,18}{\pgfmathsetmacro{\l}{ifthenelse(mod(\j,5)==0,2.66,2.60)}\draw[gray] (4*\j:2.5) -- (4*\j:\l);}
\foreach \j in {1,...,11}{\pgfmathsetmacro{\l}{ifthenelse(mod(\j,5)==0,2.66,2.60)}\draw[gray] (180+4*\j:2.5) -- (180+4*\j:\l);}
\draw[black!50,dashed] (180:2.5) -- (0:2.5);
\draw[black,very thick] (0:2.35) -- (0:2.7);
\draw[black,very thick] (180:2.35) -- (180:2.7);
\node[anchor=south west,font=\small,inner sep=1.5pt] at (0:2.72) {$0$};
\node[anchor=south east,font=\small,inner sep=1.5pt] at (180:2.72) {$\pi$};
\fill (0,0) circle (1.2pt) node[below right=-1pt,font=\scriptsize] {$O$};
\draw[red!70,dashed] (2.5000,0.0000) -- (-2.4939,-0.1744);
\fill[red] (0.0030,-0.0872) circle (1.2pt);
\draw[red!70,dashed] (-2.4939,-0.1744) -- (2.4032,0.6891);
\fill[red] (-0.0454,0.2574) circle (1.2pt);
\draw[red!70,dashed] (2.4032,0.6891) -- (-2.0225,-1.4695);
\fill[red] (0.1903,-0.3902) circle (1.2pt);
\draw[red!70,dashed] (-2.0225,-1.4695) -- (1.0959,2.2470);
\fill[red] (-0.4633,0.3888) circle (1.2pt);
\fill (2.5000,0.0000) circle (1.5pt);
\node[font=\footnotesize,anchor=north west,inner sep=2pt] at (2.7500,0.0000) {$c_0$};
\fill (-2.4939,-0.1744) circle (1.5pt);
\node[font=\footnotesize,anchor=north east,inner sep=2pt] at (-2.7433,-0.1918) {$c_1$};
\fill (2.4032,0.6891) circle (1.5pt);
\node[font=\footnotesize,anchor=west,inner sep=2pt] at (2.6435,0.7580) {$c_2$};
\fill (-2.0225,-1.4695) circle (1.5pt);
\node[font=\footnotesize,anchor=east,inner sep=2pt] at (-2.2248,-1.6164) {$c_3$};
\fill (1.0959,2.2470) circle (1.5pt);
\node[font=\footnotesize,anchor=south west,inner sep=2pt] at (1.2055,2.4717) {$c_4$};
\end{tikzpicture}
\hspace{2mm}
\begin{tikzpicture}[baseline={(0,0)},scale=0.85]
\draw[black,dotted] (0,0) circle (2.4);
\draw[black!50,dashed] (180:2.4) -- (0:2.4);
\fill (0,0) circle (0.9pt) node[above left=-1pt,font=\scriptsize] {$O$};
\foreach \a/\cA/\cB/\s/\sl/\sx in {
  -88/{(-2.3725,-0.3622)}/{(2.3920,-0.1958)}/{(0.0097,-0.2790)}/{(0.2730,-0.5245)}/0,
  100/{(2.0702,1.2142)}/{(-2.3606,0.4329)}/{(-0.1452,0.8235)}/{(-0.4401,1.0300)}/1,
  -64/{(-1.1500,-2.1065)}/{(2.3680,-0.3907)}/{(0.6090,-1.2486)}/{(0.9494,-1.3658)}/2,
  140/{(-0.5703,2.3313)}/{(-2.3949,0.1568)}/{(-1.4826,1.2440)}/{(-1.1240,1.2754)}/3}{
  \draw[gray!80] (0,0) -- (\a:2.52);
  \draw[red!70,dashed] \cA -- \cB;
  \fill[red] \s circle (1.4pt);
  \node[red,font=\footnotesize,inner sep=1pt] at \sl {$S_{\sx}$};
}
\node[gray!40!black,font=\scriptsize,anchor=north] at (-88:2.54) {$-\tfrac{\pi}{2}+\tfrac{1}{2}\alpha$};
\node[gray!40!black,font=\scriptsize,anchor=south] at (100:2.54) {$\tfrac{\pi}{2}+\tfrac{5}{2}\alpha$};
\node[gray!40!black,font=\scriptsize,anchor=west] at (-64:2.54) {$-\tfrac{\pi}{2}+\tfrac{13}{2}\alpha$};
\node[gray!40!black,font=\scriptsize,anchor=east] at (140:2.54) {$\tfrac{\pi}{2}+\tfrac{25}{2}\alpha$};
\end{tikzpicture}
\caption{Anchors and pivots for $h=3$, with increased $\alpha$ for visualization purposes. Left:
The anchors $c_0,c_2,c_4$ have the offsets
$0,4\alpha,16\alpha$ from $0$, and $c_1,c_3$ the offsets $\alpha,9\alpha$ from
$\pi$.
The pivot $S_i$ (red) is the
midpoint of the chord $c_ic_{i+1}$ (dashed). Right: the (magnified) neighborhood of $O$. The pivot $S_i$ lies at distance $\sin\beta_i$ from $O$, on the ray
perpendicular to the chord $c_ic_{i+1}$.
}
\label{fig:anchors-app}
\end{figure}
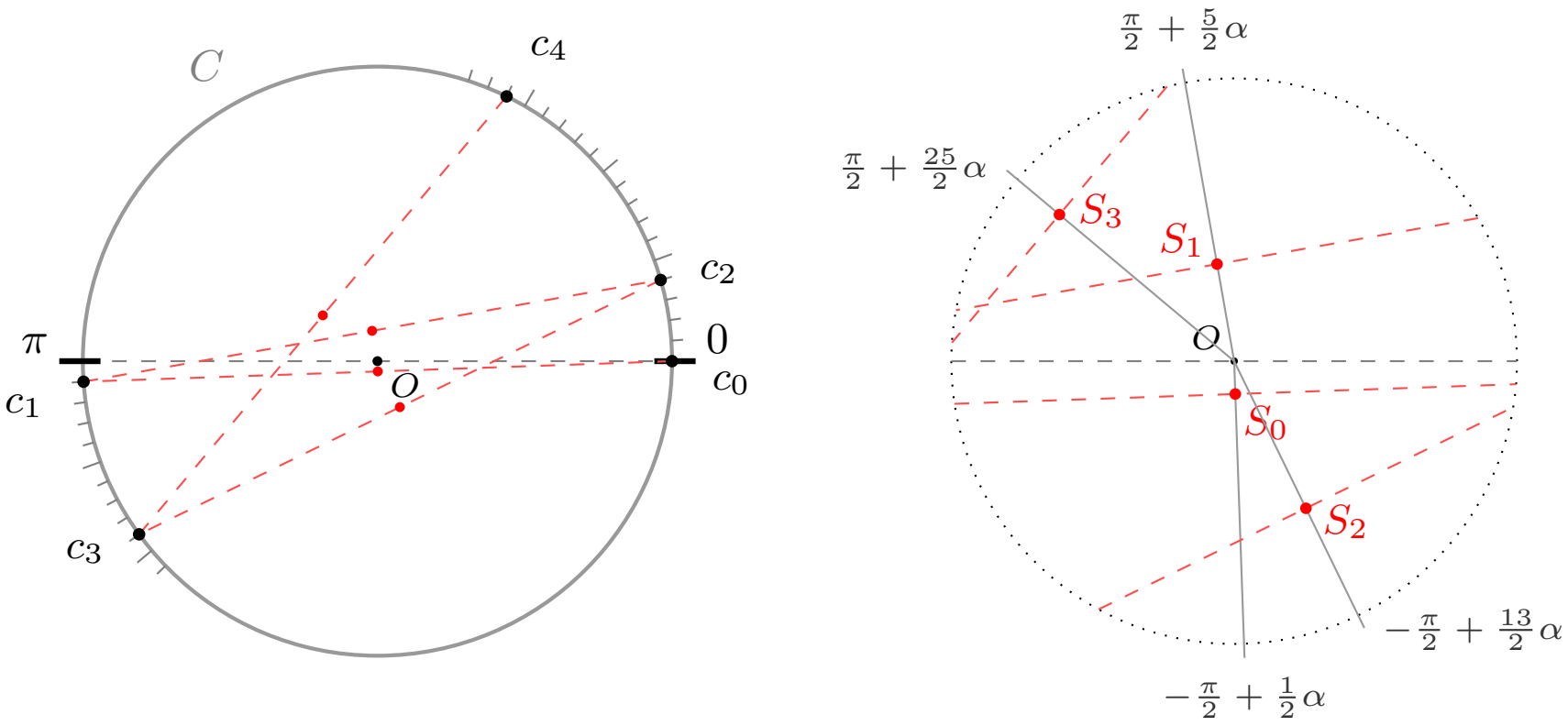

Let $C$ be the unit circle centered at the origin~$O$. The \emph{anchor} of
level $i$, $0\le i\le N$, is $c_i=\e(\theta_i)$, where $\theta_i=i^2\alpha$
for even $i$ and $\theta_i=\pi+i^2\alpha$ for odd~$i$. Consecutive levels lie
on opposite sides of $C$, and since the offsets $i^2\alpha$ grow
quadratically, the anchor farthest from $c_i$ is $c_{\tau(i)}$, where
$\tau(0)=1$ and $\tau(i)=i-1$ for $i\ge1$ (see Figure~\ref{fig:anchors-app}, left). The next lemma shows that points within distance $\rho$ of the anchors inherit this property, for $\rho=\alpha^2/(10\pi^2)<\alpha/100$.

\levels* \label{lem:levels*}

\begin{proof}
Let $\Delta_{ij}=|i^2-j^2|\alpha\le\pi/100$. If $c_i$ and $c_j$ have the same parity, the distance between them is $2\sin\frac{\Delta_{ij}}2\le2\sin\frac\pi{200}$, while if they have different parity the distance is $2\cos\frac{\Delta_{ij}}2\ge2\cos\frac\pi{200}$. The index
$\tau(i)$ has parity opposite to $i$, and $\Delta_{ij}\ge\Delta_{i\tau(i)}+2\alpha$
for every other $j$ of opposite parity: for $i\ge1$ we have
$\Delta_{i,i-1}=(2i-1)\alpha$, $\Delta_{ij}\ge\Delta_{i,i+1}=(2i+1)\alpha$ for
$j>i$, and $\Delta_{ij}\ge\Delta_{i,i-3}=(6i-9)\alpha\ge(2i+1)\alpha$ for
$j\le i-3$. If $i=0$, we have $\Delta_{01}=\alpha$, $\Delta_{0j}\ge9\alpha$ for $j\ge3$.

Suppose that $j$ and $i$ have opposite parity. Using that $\Delta_{i\tau(i)}\ge\alpha$, $\Delta_{ij}\ge\Delta_{i\tau(i)}+2\alpha$ and $\sin t\ge2t/\pi$ on $[0,\pi/2]$, we derive
\begin{align*}
\|c_i-c_{\tau(i)}\|-\|c_i-c_j\|&= 2\cos\tfrac{\Delta_{i\tau(i)}}{2} -2\cos\tfrac{\Delta_{ij}}{2} =4\sin\tfrac{\Delta_{i\tau(i)}+\Delta_{ij}}4\sin\tfrac{\Delta_{ij}-\Delta_{i\tau(i)}}4\\
  &\ge\tfrac{(\Delta_{i\tau(i)}+\Delta_{ij})(\Delta_{ij}-\Delta_{i\tau(i)})}{\pi^2}\ge\tfrac{8\alpha^2}{\pi^2}>4\rho.
\end{align*}
If $j$ and $i$ have the same parity, $c_i$ and $c_j$ are even closer, so the inequality also holds.
Moving each point by at most $\rho$
changes each distance by at most $2\rho$, which yields the conclusion.
\end{proof}

The previous lemma shows that, if every point lies within distance $\rho$ of the anchor of its level, then the farthest neighbors of a point of level $i$ lie in level $\tau(i)$. We next show how to determine the precise farthest neighbor within that level.

Let $K$ be a circle with center
$S$ and radius $R$, and let $y\ne S$. Then for every angle~$\varphi$,
\begin{equation}\label{eq:sightline}
  \|y-(S+R\,\e(\varphi))\|^2=\|y-S\|^2+R^2+2R\|y-S\|\cos(\varphi-\psi),
  \qquad\psi=\arg(S-y).
\end{equation}
Consequently, among finitely many points of $K$, the farthest from $y$ is the one whose
angle about $S$ is closest to the angle of the vector $S-y$, called the \emph{sightline direction} $\psi$.
Let $\beta_i=(2i+1)\alpha/2$, let the \emph{pivot} $S_i$ be the midpoint of
$c_ic_{i+1}$, and let $K_i$ be the circle with diameter $c_ic_{i+1}$. As observed in the proof of Lemma~\ref{lem:levels}, $\|c_{i+1}-c_i \|=2\cos \tfrac{\Delta_{i,i+1}}{2}=2\cos \tfrac{(2i+1)\alpha}{2}$. Hence, the
radius $R_i$ of $K_i$ is $\cos\beta_i$. We write $K_i(\varphi)=S_i+R_i\e(\varphi)$.
Recall that $\theta_i=i^2\alpha$
for even $i$ and $\theta_i=\pi+i^2\alpha$ for odd~$i$. Let $\vt_i=\theta_i+\beta_i$.

\pivots* \label{lem:pivots*}

\begin{proof}
Let $S=\sin\beta_i\,\e(\vt_i-\frac\pi2)$. Observe that
\begin{align*}
\e(\vt\mp\beta)
&=\bigl(\cos(\vt\mp\beta),\ \sin(\vt\mp\beta)\bigr)\\
&=\bigl(\cos\vt\cos\beta\pm\sin\vt\sin\beta,\ \ \sin\vt\cos\beta\mp\cos\vt\sin\beta\bigr)\\
&=\cos\beta\,(\cos\vt,\ \sin\vt)\ \pm\ \sin\beta\,(\sin\vt,\ -\cos\vt)\\
&=\cos\beta\,\bigl(\cos\vt,\ \sin\vt\bigr)\ \pm\ \sin\beta\,\bigl(\cos(\vt-\tfrac\pi2),\ \sin(\vt-\tfrac\pi2)\bigr)\\
&=\cos\beta\,\e(\vt)\pm\sin\beta\,\e(\vt-\tfrac\pi2).
\end{align*}
Hence,
\[S+R_i\,\e(\vt_i)
=\sin\beta_i\,\e(\vt_i-\tfrac\pi2)+\cos\beta_i\,\e(\vt_i)=\e(\vt_i-\beta_i)=\e(\theta_i)=c_i
\]
and
\begin{align*}
S-R_i\,\e(\vt_i)
&=\sin\beta_i\,\e(\vt_i-\tfrac\pi2)-\cos\beta_i\,\e(\vt_i)=-\e(\vt_i+\beta_i)=-\e(\theta_i+2\beta_i)\\
&=-\e\bigl(\theta_i+(2i+1)\alpha\bigr)=\e\bigl(\theta_i+(2i+1)\alpha+\pi\bigr)=\e(\theta_{i+1})=c_{i+1}.
\end{align*}
This shows that  $K_i(\vt_i)=c_i$ and $K_i(\vt_i+\pi)=c_{i+1}$, and also that $S=S_i$. Thus,
\[
\|S_i\|
=\bigl\|\sin\beta_i\,\e(\vt_i-\tfrac\pi2)\bigr\|
  =\sin\beta_i\le\beta_i
 =\bigl(i+\tfrac12\bigr)\alpha.
\]
Finally,
\begin{align*}
\|K_i(\varphi)-c_i\|
&=\bigl\|\bigl(S_i+R_i\,\e(\varphi)\bigr)-\bigl(S_i+R_i\,\e(\vt_i)\bigr)\bigr\|=R_i\,\|\e(\varphi)-\e(\vt_i)\|\\
&=R_i\sqrt{2-2\cos(\varphi-\vt_i)}=R_i\sqrt{4\sin^2\tfrac{\varphi-\vt_i}{2}}=2R_i\sin\frac{|\varphi-\vt_i|}{2}\\
&\leq |\varphi-\vt_i|.
\qedhere
\end{align*}
\end{proof}

In particular, from $\|S_i\|\le(i+\frac12)\alpha$ we derive that all pivots lie within distance $N\alpha$ of the center of~$C$. See Figure~\ref{fig:anchors-app} (right).

Level $i\ge1$ is placed on the \emph{landing arc}
$A_i=\{K_i(\varphi):\vt_i\le\varphi\le\vt_i+\rho\}$.Since
$\|K_i(\varphi)-c_i\|\le|\varphi-\vt_i|$, all points
of~$A_i$ are within distance $\rho$ of~$c_i$.

For $y\in K_{i+1}$, let
$\varphi_{i+1}(y)=\arg(y-S_{i+1})$ be its angle about its own pivot, and
$\psi_i(y)=\arg(S_i-y)$ its sightline direction through the previous pivot. At $c_{i+1}\in K_i\cap K_{i+1}$ we have $\varphi_{i+1}(c_{i+1})=\vt_{i+1}$ (since, by Lemma~\ref{lem:pivots}, $K_{i+1}(\vt_{i+1})=c_{i+1}$) and $\psi_i(c_{i+1})=\arg(S_i-c_{i+1})=\arg(c_{i+1}-S_i)-\pi=\vt_i$ (since, by Lemma~\ref{lem:pivots},$K_i(\vt_i+\pi)=c_{i+1}$). The next lemma shows that, when $y$ moves along $A_{i+1}$, its sightline turns at almost
the same speed:

\transfer* \label{lem:transfer*}

\begin{proof}

Let  $d=S_i-S_{i+1}=\frac12(c_i+c_{i+1})-\frac12(c_{i+1}+c_{i+2})=\frac12(c_i-c_{i+2})$. As $c_i,c_{i+2}$ lie on the same
side and $\theta_{i+2}-\theta_i=(4i+4)\alpha$, we have
\begin{align*}
d
&=\tfrac12\bigl(c_i-c_{i+2}\bigr)
 =\tfrac12\bigl(\e(\theta_i)-\e(\theta_i+(4i+4)\alpha)\bigr)\\
&=\tfrac12\bigl(\e\bigl((\theta_i+(2i+2)\alpha)-(2i+2)\alpha\bigr)
 -\e\bigl((\theta_i+(2i+2)\alpha)+(2i+2)\alpha\bigr)\bigr).
\end{align*}
Using that $\e(\vt\mp\beta)
=\cos\beta\,\e(\vt)\pm\sin\beta\,\e(\vt-\tfrac\pi2),$ we derive
\begin{align*}
\e(m-h)-\e(m+h)&=\bigl(\cos h\,\e(m)+\sin h\,\e(m-\tfrac\pi2)\bigr)-\bigl(\cos h\,\e(m)-\sin h\,\e(m-\tfrac\pi2)\bigr)\\&=2\sin h\,\e(m-\tfrac\pi2).
\end{align*}
Hence, $d=\sin\bigl((2i+2)\alpha\bigr)\,\e\bigl(\theta_i+(2i+2)\alpha-\tfrac\pi2\bigr)
 =\sin\bigl((2i+2)\alpha\bigr)\,\e(\mu),$ where $\mu=\theta_i+(2i+2)\alpha-\frac\pi2$.

In particular,
\[
\|d\|=\sin\bigl((2i+2)\alpha\bigr)\le(2i+2)\alpha\le 2N\alpha
\le\frac{2\pi}{100N}<\frac1{30}.
\]
Additionally,
\[
R_{i+1}=\cos\beta_{i+1}=\cos\frac{(2i+3)\alpha}{2}\ge\cos(N\alpha)
\ge\cos\frac{\pi}{100N}>0.99
\]
and, for $y\in K_{i+1}$,
\[
\|y-S_i\|=\bigl\|(y-S_{i+1})-d\bigr\|\ge\|y-S_{i+1}\|-\|d\|
=R_{i+1}-\|d\|>0.95.
\]
Write $y=S_{i+1}+R_{i+1}\e(\varphi_{i+1})$ and
$v=y-S_i=-t\,\e(\psi_i)$, where $\varphi_{i+1}=\varphi_{i+1}(y)$,
$\psi_i=\psi_i(y)$ and $t=\|y-S_i\|$. Since $v+d=y-S_{i+1}=R_{i+1}\e(\varphi_{i+1})$ and $d$ is constant,
$dv/d\varphi_{i+1}=R_{i+1}\e(\varphi_{i+1}+\frac\pi2)$. Hence, $dv/d\varphi_{i+1}$ is $v+d$ rotated
by~$\frac\pi2$ (see Figure~\ref{fig:transfer}). Differentiating $v=-t\,\e(\psi_i)$ also gives
\[dv/d\varphi_{i+1}=-(dt/d\varphi_{i+1})\,\e(\psi_i)
 -t\,(d\psi_i/d\varphi_{i+1})\,\e(\psi_i+\frac\pi2).
 \]

\begin{figure}[tbp]
\centering
\begin{tikzpicture}[>=Stealth,scale=1.0]
\coordinate (y) at (0,0);
\coordinate (Si) at (6,0);
\coordinate (Sj) at (4.6,1.3);
\coordinate (F) at (4.6,0);
\draw[level0,thick] (Sj) ++ (182:4.780) arc[start angle=182, end angle=211, radius=4.780];
\node[level0,font=\small,anchor=east] at ($(Sj)+(183:4.78)$) {$K_{i+1}$};
\draw[black!70,thick,->] (y) -- (8.3,0);
\draw[level0] (Sj) -- (y);
\draw[densely dashed] (Sj) -- (F);
\draw (4.6,0.18) -- (4.78,0.18) -- (4.78,0);
\draw[red!80!black,->] (Sj) -- (Si) node[midway,above right=-1pt,font=\footnotesize] {$d$};
\draw (1.3,0) arc[start angle=0, end angle=15.8, radius=1.3];
\node[font=\footnotesize] at (7.9:1.62) {$\gamma$};
\draw[->,thick] (y) -- (285.8:1.5) node[right,font=\scriptsize] {$R_{i+1}\,d\varphi_{i+1}$};
\draw[->,densely dotted,thick] (y) -- (0,-1.443) node[left,font=\scriptsize] {$R_{i+1}\cos\gamma\,d\varphi_{i+1}$};
\fill (y) circle (1.6pt) node[above left,font=\small] {$y$};
\fill[red] (Si) circle (1.6pt) node[above right=-1pt,red,font=\small] {$S_i$};
\fill[red] (Sj) circle (1.6pt) node[above,red,font=\small] {$S_{i+1}$};
\fill (F) circle (1.2pt) node[below left=-1pt,font=\small] {$F$};
\draw[|<->|,gray] (0,-1.95) -- (4.6,-1.95) node[midway,below,black,font=\scriptsize] {$R_{i+1}\cos\gamma$};
\draw[|<->|,gray] (4.6,-1.95) -- (6,-1.95) node[midway,below,black,font=\scriptsize] {$\langle d,\e(\psi_{i})\rangle$};
\draw[|<->|,gray] (0,-2.65) -- (6,-2.65) node[midway,below,black,font=\scriptsize] {$t$};
\end{tikzpicture}
\caption{
Situation in the proof of Lemma~\ref{lem:transfer} with increased distances. The point $y$ moves on $K_{i+1}$
with speed $R_{i+1}$ per unit of~$\varphi_{i+1}$, perpendicular to the radius.
Only the component $R_{i+1}\cos\gamma$ perpendicular to the sightline turns
the sightline. Hence, if $t=\|y-S_i\|$ and $d=S_i-S_{i+1}$, then
$d\psi_i/d\varphi_{i+1}=R_{i+1}\cos\gamma/t=1-\langle d,\e(\psi_{i})\rangle/t$.
}
\label{fig:transfer}
\end{figure}
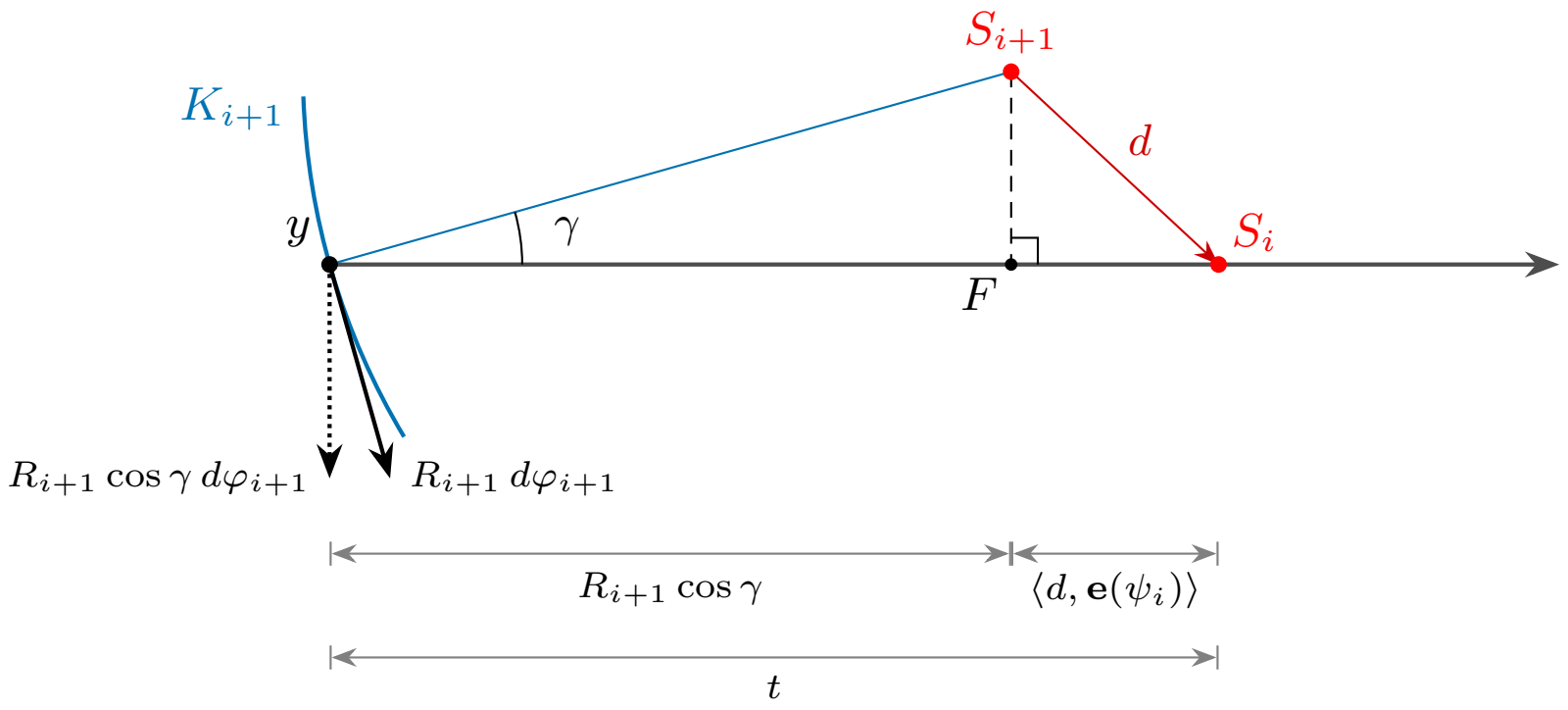

The inner product of $v+d$ rotated
by~$\frac\pi2$ and $\e(\psi_i+\frac\pi2)$ is equal to $\langle v+d,e(\psi_i)\rangle=-t+\langle d,\e(\psi_i)\rangle$.
Additionally,
\[
\Bigl\langle -\frac{dt}{d\varphi_{i+1}}\,\e(\psi_i)
 -t\,\frac{d\psi_i}{d\varphi_{i+1}}\,\e(\psi_i+\tfrac\pi2),\
 \e(\psi_i+\tfrac\pi2)\Bigr\rangle
=-t\,\frac{d\psi_i}{d\varphi_{i+1}}.
\]
Therefore, we obtain
\[
\frac{d\psi_i}{d\varphi_{i+1}}=1-\frac{\langle d,\e(\psi_i)\rangle}{t}.
\]

Since $\|d\|=\sin((2i+2)\alpha)>0$, we have $d=\|d\|\e(\mu)$, and
$\mu=\theta_i+\beta_i+\beta_{i+1}-\frac\pi2=\vt_i+\beta_{i+1}-\frac\pi2$
because $(2i+2)\alpha=\beta_i+\beta_{i+1}$ and $\vt_i=\theta_i+\beta_i$. Hence
\[
\langle d,\e(\psi_i)\rangle
=\|d\|\cos(\psi_i-\mu)
=\|d\|\cos\bigl((\psi_i-\vt_i-\beta_{i+1})+\tfrac\pi2\bigr)
=\|d\|\sin\bigl(\beta_{i+1}-(\psi_i-\vt_i)\bigr).
\]

Consequently,
\[
\frac{d\psi_i}{d\varphi_{i+1}}
=1-\frac{\langle d,\e(\psi_i)\rangle}{t}
=1-\frac{\|d\|\sin\bigl(\beta_{i+1}-(\psi_i-\vt_i)\bigr)}{t}\geq 1-\frac{\|d\|}{t}>1-\frac{1/30}{0.95}>\frac{1}{2}.
\]

We derive that
$\frac{d\psi_i}{d\varphi_{i+1}}>\frac12$ everywhere on~$K_{i+1}$. %
Write $x(y)=\psi_i(y)-\vt_i$ and $u(y)=\varphi_{i+1}(y)-\vt_{i+1}$. As observed right before this lemma, $x(c_{i+1})=u(c_{i+1})=0$.  For all points $y\in A_{i+1}$, we have $0\le u(y)\le\rho$. Observe that $\frac{dx}{du}=\frac{d\psi_i}{d\varphi_{i+1}}> \frac{1}{2}$. The mean value theorem then gives
$x(y)\ge u(y)/2\ge0$ on~$A_{i+1}$.
Note that $\rho<\alpha/100<\beta_{i+1}$. As long as
$0<\beta_{i+1}-x(y)<\pi$, we have
$\frac12<\frac{dx}{du}<1$. Starting from $x(y)=u(y)=0$, this gives $0\le x(y)\le u(y)$ for all $u > 0$. In fact, the condition $0<\beta_{i+1}-x(y)<\pi$ is always satisfied on $A_{i+1}$: The upper bound
holds since $x(y)\ge0$ and $\beta_{i+1}<\pi$. On the other hand, if $\beta_{i+1}-x(y)\leq 0$, then by continuity there would be a first point where $x(y)=\beta_{i+1}$. However, right before that point, we would have $\rho<x(y)<\beta_{i+1}$ and, since $0<\beta_{i+1}-x(y)<\pi$, we would also have $x(y)\le u(y)\le\rho$. We obtain
a contradiction.

 Hence on all of $A_{i+1}$,
\[
0\le\psi_i(y)-\vt_i\le\varphi_{i+1}(y)-\vt_{i+1}\le\rho<\beta_{i+1}.
\]
There, $0<\beta_{i+1}-x(y)\le\beta_{i+1}$ and $\sin s\le s$ give
\[
1-\frac{d\psi_i}{d\varphi_{i+1}}
=\frac{\|d\|\sin(\beta_{i+1}-x(y))}{t}
\le\frac{(2i+2)\alpha\cdot\beta_{i+1}}{0.95}
=\frac{(i+1)(2i+3)\alpha^2}{0.95}
<3N^2\alpha^2,
\]
since $i+1\le N-1$ gives $(i+1)(2i+3)\le(N-1)(2N-1)<2N^2$. So $\lambda\le d\psi_i/d\varphi_{i+1}<1$ on $A_{i+1}$. This proves the first claim of the lemma.

Let us show the remaining claims of the lemma.
Let $y_0=c_{i+1}$ and $y_1=K_{i+1}(\vt_{i+1}+\rho)$ be the endpoints of
$A_{i+1}$. Since $d\psi_i/d\varphi_{i+1}\ge\lambda$ on $A_{i+1}$, the mean
value theorem gives $\psi_i(y_1)\ge\psi_i(y_0)+\lambda\rho=\vt_i+\lambda\rho$. By
the intermediate value theorem, for every $\psi\in[\vt_i,\vt_i+\lambda\rho]$
there is a point $Y_{i+1}(\psi)\in A_{i+1}$ with $\psi_i(Y_{i+1}(\psi))=\psi$. Next, we show that no other point in $K_{i+1}$ satisfies this property.

A point $y$ satisfies $\psi_i(y)=\psi$ exactly when
$y=S_i-t\,\e(\psi)$ for some $t>0$. Then $y-S_{i+1}=d-t\,\e(\psi)$. Observe that
$y\in K_{i+1}$ if and only if $\|y-S_{i+1}\|^2=R_{i+1}^2$. Hence, $y\in K_{i+1}$ if and only if
\[
t^2-2t\langle d,\e(\psi)\rangle+\|d\|^2-R_{i+1}^2=0.
\]

Since the product of the two roots of this equation is
$\|d\|^2-R_{i+1}^2$ and this term is negative, we derive that the equation has exactly one positive root.  Hence $Y_{i+1}(\psi)$ is the only point of
$K_{i+1}$ with sightline direction~$\psi$.

It remains to prove the inequality at the end of the statement. Let $\vt_i\le\psi<\psi'\le\vt_i+\lambda\rho$. Let $\Delta\varphi=\varphi_{i+1}(Y_{i+1}(\psi'))-\varphi_{i+1}(Y_{i+1}(\psi))$.
Since $\frac{d\psi_i}{d\varphi_{i+1}}>\frac12$,  $\psi_i$ is strictly increasing in $\varphi_{i+1}$ on $A_{i+1}$ and
$\psi_i(Y_{i+1}(\psi))=\psi<\psi'=\psi_i(Y_{i+1}(\psi'))$, we have $\Delta\varphi>0$.

By the mean value
theorem, $\psi'-\psi=c\,\Delta\varphi$ for some $c\in[\lambda,1)$. Hence, $\psi'-\psi\le\Delta\varphi$ and
$(\psi'-\psi)/\lambda\geq \Delta\varphi$.
\end{proof}

Informally speaking, Lemma~\ref{lem:transfer} says that moving a point along its own level's arc steers its sightline smoothly and almost one-to-one across the previous level's arc. Each child can therefore be placed to point at its parent, while staying near its anchor.

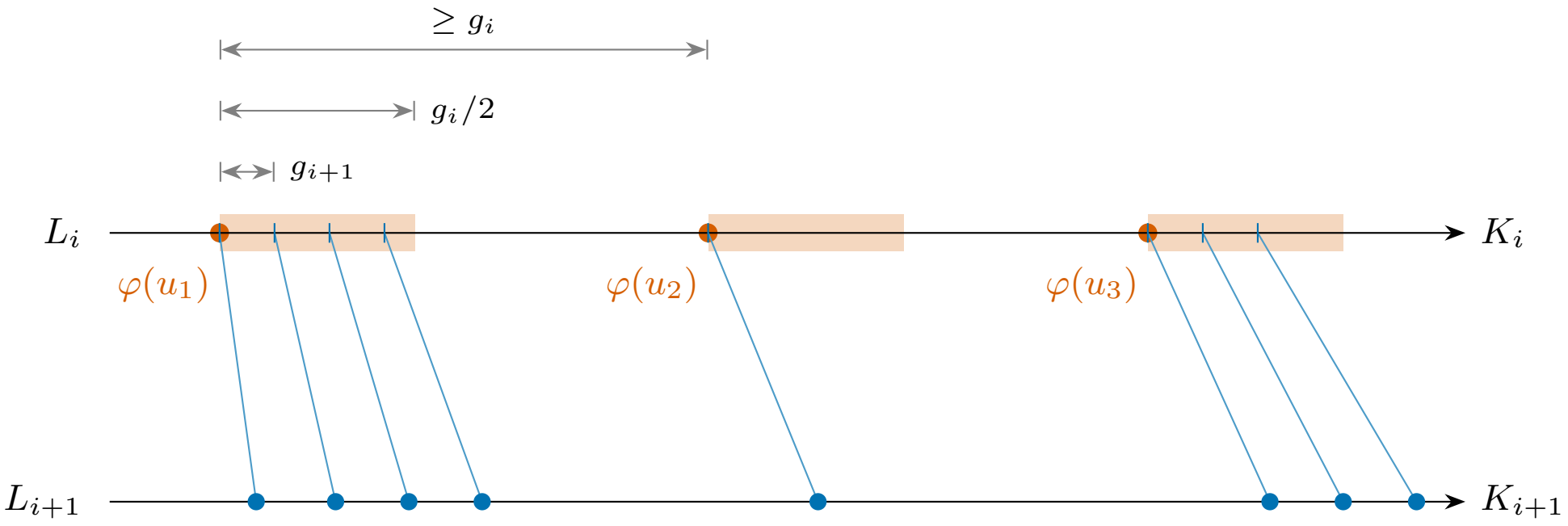
\begin{figure}[tbp]
\centering
\begin{tikzpicture}[>=Stealth,x=1cm,y=1cm]
\foreach \x/\nm in {0.6/u_1, 4.6/u_2, 8.2/u_3}{
  \fill[level1!25] (\x,2.05) rectangle ({\x+1.6},2.35);
  \fill[level1] (\x,2.2) circle (2.2pt);
  \node[level1,font=\footnotesize,anchor=north east,inner sep=2pt] at (\x,2.0) {$\varphi(\nm)$};
}
\draw[->] (-0.3,2.2) -- (10.8,2.2) node[right,font=\footnotesize] {$K_i$};
\draw[->] (-0.3,0) -- (10.8,0) node[right,font=\footnotesize] {$K_{i+1}$};
\node[font=\footnotesize,anchor=east] at (-0.4,2.2) {$L_i$};
\node[font=\footnotesize,anchor=east] at (-0.4,0) {$L_{i+1}$};
\draw[|<->|,gray] (0.6,3.2) -- (2.2,3.2) node[pos=1,black,right,font=\scriptsize] {$g_i/2$};
\draw[|<->|,gray] (0.6,2.7) -- (1.05,2.7) node[pos=1,black,right,font=\scriptsize] {$g_{i+1}$};
\draw[|<->|,gray] (0.6,3.7) -- (4.6,3.7) node[midway,black,above,font=\scriptsize] {$\ge g_i$};
\foreach \a/\b in {0.6/0.9, 1.05/1.55, 1.5/2.15, 1.95/2.75, 4.6/5.5, 8.2/9.2, 8.65/9.8, 9.1/10.4}{
  \draw[level0!70,thin] (\a,2.2) -- (\b,0);
  \draw[level0] (\a,2.12) -- (\a,2.28);
  \fill[level0] (\b,0) circle (2pt);
}
\end{tikzpicture}
\caption{The placement of level $i+1$, schematically and not to scale. Top:
the angles $\varphi(u)$ of the points of $L_i$ about $S_i$, which are at
least $g_i$ apart. The children of $u$ receive the sightline directions
$\varphi(u)+l\,g_{i+1}$, $l=0,1,\dots$, all inside the window
$[\varphi(u),\varphi(u)+g_i/2)$ (shaded), which is closer to $\varphi(u)$
than to the angle of any other point of $L_i$. Bottom: the resulting angles
about $S_{i+1}$; by Lemma~\ref{lem:transfer}, their order is kept and their
differences do not shrink.}
\label{fig:fan}
\end{figure}

\subparagraph{Placement.}
Let $\delta=\rho/(2n)$, $g_1=\delta$ and $g_{i+1}=g_i/(2n)$. Put
$p_{r_0}=c_0$, and put the vertices $v_0=r_1,v_1,\dots$ of $L_1$ at
$p_{v_l}=K_1(\vt_1+l\delta)$. Let $\varphi(v)$ be the angle of $p_v$ about
the pivot of its level. For $1\le i\le h-1$ and $u\in L_i$ with children
$w_0,w_1,\dots$, put $p_{w_l}=Y_{i+1}(\varphi(u)+l\,g_{i+1})$.
So, for the first child of $u$, the ray with origin at that point passing through $S_i$ contains $p_u$,
and the other children
fan out in tiny steps (Figure~\ref{fig:fan}).

\invariants* \label{lem:invariants*}
\begin{proof}

For~(i), we prove the stronger bound
$0\le\varphi(v)-\vt_i\le\lambda^{1-i}(n-2^{1-i})\delta$. Let us show that this suffices. Since $1\le i\le N-1$ and $0<\lambda<1$, we have
$\lambda^{1-i}\le\lambda^{-N}$. By Bernoulli's inequality
$(1-x)^N\ge1-Nx$,
\[
\lambda^N=(1-3N^2\alpha^2)^N\ge1-3N^3\alpha^2>0.997,
\]
so $\lambda^{-N}<1.01$. As $\delta=\rho/(2n)$, we obtain
\[
\lambda^{1-i}\bigl(n-2^{1-i}\bigr)\delta<\lambda^{-N}n\delta<1.01\,n\delta
=0.505\,\rho<0.51\,\rho.
\]

We next prove the bound $0\le\varphi(v)-\vt_i\le\lambda^{1-i}(n-2^{1-i})\delta$. We use induction on~$i$.
For $i=1$, the $l$-th vertex $v_l$ of $L_1$ has
$\varphi(v_l)-\vt_1=l\delta\le(n-1)\delta$, which gives the required bound because $\lambda^{1-i}\geq 1$.

Now let $1\le i<h$ and assume the bound for all vertices of $L_i$. Let $w$ be
the $l$-th child of $u\in L_i$ (so $w\in L_{i+1}$),  and let $\psi=\varphi(u)+l\,g_{i+1}$, so that
$p_w=Y_{i+1}(\psi)$ by the placement rule. Since $0\le l<n$ and $g_{i+1}=g_i/(2n)$,
\begin{equation}\label{eq:window}
0\le\psi-\varphi(u)=l\,g_{i+1}<n\,g_{i+1}=g_i/2.
\end{equation}
Moreover, $g_i=(2n)^{1-i}\delta\le2^{1-i}\delta$, so $g_i/2\le2^{-i}\delta$.
Writing $\psi-\vt_i=(\varphi(u)-\vt_i)+(\psi-\varphi(u))$ and using the
induction hypothesis for~$u$, we get
\[
0\le\psi-\vt_i<\lambda^{1-i}\bigl(n-2^{1-i}\bigr)\delta+2^{-i}\delta
\le\lambda^{1-i}\bigl(n-2^{-i}\bigr)\delta
<\lambda^{-N}n\delta<0.505\,\rho<\lambda\rho,
\]
where the last step uses $\lambda>0.99$.

Hence $\psi\in[\vt_i,\vt_i+\lambda\rho]$,
so the point $p_w=Y_{i+1}(\psi)$ is well defined and lies on~$A_{i+1}$.
As observed before Lemma~\ref{lem:transfer}, the ray from $c_{i+1}$ through
$S_i$ has direction $\e(\vt_i)$, so $Y_{i+1}(\vt_i)=c_{i+1}$, whose angle
about $S_{i+1}$ is $\vt_{i+1}$.
Lemma~\ref{lem:transfer}, applied to $\vt_i\le\psi$, gives
\[
0\le\psi-\vt_i\le\varphi(w)-\vt_{i+1}\le\frac{\psi-\vt_i}{\lambda}
<\lambda^{-i}\bigl(n-2^{-i}\bigr)\delta
=\lambda^{1-(i+1)}\bigl(n-2^{1-(i+1)}\bigr)\delta,
\]
which is the bound we need to prove for $w\in L_{i+1}$.
(If $\psi=\vt_i$, then $p_w=c_{i+1}$
and $\varphi(w)=\vt_{i+1}$, so the bound holds trivially.) This proves~(i).
It also shows that $\varphi(u)+l\,g_{i+1}\in[\vt_i,\vt_i+\lambda\rho]$ for
every $u\in L_i$ and every~$l<n$, so the placement is well defined.
For~(iii), let $2\le i\le h$, and let $v\in L_i$ be the $l$-th child of its
parent $u\in L_{i-1}$. By construction, $p_v=Y_i(\varphi(u)+l\,g_i)$, so
$\psi_{i-1}(p_v)=\varphi(u)+l\,g_i$, and~\eqref{eq:window}  gives $0\le\psi_{i-1}(p_v)-\varphi(u)<g_{i-1}/2$.
For~(ii), we use induction on~$i$. For $i=1$, the angles $\vt_1+l\delta$ of
distinct vertices of $L_1$ differ by at least $\delta=g_1$. Now let
$1\le i<h$, assume~(ii) for $L_i$, and let $w\ne w'$ be vertices of
$L_{i+1}$ with parents $u,u'\in L_i$. Write $\psi=\psi_i(p_w)$ and
$\psi'=\psi_i(p_{w'})$. If $u=u'$, then $w$ and $w'$ are the $l$-th and
$l'$-th children of~$u$ with $l\ne l'$, so
$|\psi-\psi'|=|l-l'|\, g_{i+1}\ge g_{i+1}$. If $u\ne u'$, we may assume
$\varphi(u)<\varphi(u')$. Then $\varphi(u')-\varphi(u)\ge g_i$ by~(ii) for
level~$i$, and by~(iii) $\psi<\varphi(u)+g_i/2$ and $\psi'\ge\varphi(u')$, so
\[
\psi'-\psi>\varphi(u')-\varphi(u)-g_i/2\ge g_i/2\ge g_{i+1}.
\]
In both cases $|\psi-\psi'|\ge g_{i+1}$. Both directions lie in
$[\vt_i,\vt_i+\lambda\rho]$ by the proof of~(i), so by
Lemma~\ref{lem:transfer},
$|\varphi(w)-\varphi(w')|\ge|\psi-\psi'|\ge g_{i+1}$. This proves~(ii).
\end{proof}

The root needs a separate argument, since there is no pivot before level~0.

\root* \label{lem:root*}

\begin{proof}
We prove that the function $t\mapsto\|c_0-K_1(\vt_1+t)\|$ is strictly decreasing on
$[0,\rho]$. This is enough for our purposes because, by the placement rule, the $l$-th vertex of
$L_1$ is at $K_1(\vt_1+l\delta)$ for $0\le l<|L_1|$,
and hence the
distances from $p_{r_0}=c_0$ to the points of $L_1$ are the values of
$t\mapsto\|c_0-K_1(\vt_1+t)\|$ at $t=0,\delta,2\delta,\dots$, with $r_1=v_0$ corresponding to the value $t=0$.
By~\eqref{eq:sightline}, the distance from $c_0$ to $K_1(\vt_1+t)$ is a
strictly increasing function of $\cos(\vt_1+t-\psi)$, where
$\psi=\arg(S_1-c_0)$. As $\cos x$ is strictly decreasing on $(0,\pi)$, it
suffices to show that $\vt_1+t-\psi\in(0,\pi)$ for all $t\in[0,\rho]$. Here $\vt_1=\theta_1+\beta_1=\pi+\tfrac{5\alpha}{2}$, and
$S_1=\sin\beta_1\,\e(\frac\pi2+\frac{5\alpha}2)$ has negative $x$- and
positive $y$-coordinate, so $S_1-c_0$ lies in the open second quadrant and
$\psi\in(\frac\pi2,\pi)$. Hence
$\vt_1+t-\psi\in(\frac{5\alpha}2,\frac\pi2+\frac{5\alpha}2+\rho)$.
\end{proof}

\subparagraph{Correctness for one tree.}
By Lemma~\ref{lem:invariants}(i), every point of level $i$ lies within
$\rho$ of $c_i$, so by Lemma~\ref{lem:levels} its farthest neighbors lie in
level~$\tau(i)$. Hence $r_0$ is the unique farthest neighbor of every point
of~$L_1$. For $v\in L_i$, $i\ge2$, with parent $u$, by
Lemma~\ref{lem:invariants}(ii),(iii) the angle $\varphi(u)$ is the unique
angle of a point of $L_{i-1}$ closest to $\psi_{i-1}(p_v)$, so $p_u$ is the
unique farthest neighbor of $p_v$ by~\eqref{eq:sightline}. Finally,
by Lemma~\ref{lem:root}, $r_1$ is the unique farthest neighbor of~$r_0$. All points are distinct,
since the anchors are at least $2\sin2\alpha>2\rho$ apart.

\subparagraph{Several components.}
All points of the construction lie within $\rho$ of points $\e(t)$ with
$t\in[0,N^2\alpha]\cup[\pi,\pi+N^2\alpha]$. Let $T_1,\dots,T_\nu$ be the
components of $G$, let $N$ be their maximum number of levels, and
$\alpha=\pi/(100\nu N^2)$. We realize $T_j$ as above and rotate it by
$j\pi/\nu$. A point $p$ then has distance at least $2\cos(N^2\alpha/2)-2\rho$ to
its intended farthest neighbor. Every point of another component lies within
$\rho$ of a point of $C$ whose angular distance to $p$ and to its antipode is
at least $\pi/\nu-N^2\alpha$, so its distance to $p$ is at most
$2\cos(\frac{\pi/\nu-N^2\alpha}2)+2\rho$. With $a=N^2\alpha/2=\pi/(200\nu)$ and
$b=\pi/(2\nu)-a$, the first bound exceeds the second by
$2(\cos a-\cos b)-4\rho$, and
$\cos a-\cos b=2\sin\frac{a+b}2\sin\frac{b-a}2\ge2\cdot\frac1{2\nu}\cdot\frac{0.49}\nu$
is much larger than $2\rho=\alpha^2/(5\pi^2)$. So each point keeps its farthest
neighbor in its own component. This proves Theorem~\ref{thm:unique}.\qed

\end{document}